\documentclass[sigconf,nonacm]{acmart}

\usepackage{multirow}
\usepackage{dblfloatfix}
\usepackage{subcaption}
\usepackage{booktabs}
\usepackage{float}
\usepackage{placeins}
\usepackage{enumitem}
\usepackage{natbib}
\usepackage{xspace}
\usepackage{graphicx}
\usepackage{xcolor}
\usepackage{hyperref}
\usepackage{cleveref}

\ifdefined\symbfit
    \let\bm\symbfit
\else
    \usepackage{bm}
\fi

\newcommand{\decreasedelta}[1]{\textcolor{red}{#1\,\ensuremath{\downarrow}}}
\newcommand{\increasedelta}[1]{\textcolor{green!50!black}{#1\,\ensuremath{\uparrow}}}

\makeatletter

\@ifundefined{authorsep}{\newlength{\authorsep}}{}
\@ifundefined{affilsep}{\newlength{\affilsep}}{}
\@ifundefined{author@bx@sep}{\newlength{\author@bx@sep}}{}
\@ifundefined{author@bx@wd}{\newlength{\author@bx@wd}}{}
\makeatother

\newcommand{\mymodel}{TMGRec\xspace}
\newcommand{\mymodelbase}{TMGRec-B\xspace}
\newcommand{\crar}{CRAR\xspace}

\AtBeginDocument{%
    }

\begin{document}

\ccsdesc[500]{Information systems~Recommender systems}
\title{TMGRec: Unifying Transition Pattern Memorization and Generalization in Generative Recommendation}

\author{Yuhao Ke}
\affiliation{%
  \institution{South China University of Technology}
  \city{Guangzhou}
  \state{Guangdong}
  \country{China}
}
\email{cs611699@mail.scut.edu.cn}

\author{Hongsen Chen}
\affiliation{%
  \institution{South China University of Technology}
  \city{Guangzhou}
  \state{Guangdong}
  \country{China}
}
\email{senchen744@gmail.com}

\author{Jingye Li}
\affiliation{%
  \institution{South China University of Technology}
  \city{Guangzhou}
  \state{Guangdong}
  \country{China}
}
\email{thdlee@foxmail.com}

\author{Xinbo Chen}
\affiliation{%
  \institution{South China University of Technology}
  \city{Guangzhou}
  \state{Guangdong}
  \country{China}
}
\email{csxinbochen@mail.scut.edu.cn}

\author{Binquan Wu}
\affiliation{%
  \institution{South China University of Technology}
  \city{Guangzhou}
  \state{Guangdong}
  \country{China}
}
\email{cskyun_ng@mail.scut.edu.cn}

\author{Boyuan Li}
\affiliation{%
  \institution{South China University of Technology}
  \city{Guangzhou}
  \state{Guangdong}
  \country{China}
}
\email{csboyuanli@mail.scut.edu.cn}

\author{Bin Deng}
\affiliation{%
  \institution{South China University of Technology}
  \city{Guangzhou}
  \state{Guangdong}
  \country{China}
}
\email{csdengbin15@mail.scut.edu.cn}

\author{Xidi Cai}
\affiliation{%
  \institution{South China University of Technology}
  \city{Guangzhou}
  \state{Guangdong}
  \country{China}
}
\email{xidicai067@gmail.com}

\author{Shaowei Zhang}
\affiliation{%
  \institution{South China University of Technology}
  \city{Guangzhou}
  \state{Guangdong}
  \country{China}
}
\email{1753387621@qq.com}

\author{Qianli Ma}
\authornote{Qianli Ma is the corresponding author.}
\affiliation{%
  \institution{South China University of Technology}
  \city{Guangzhou}
  \state{Guangdong}
  \country{China}
}
\email{qianlima@scut.edu.cn}

\begin{abstract}


Memorizing seen transitions facilitates accurate recommendation and business conversion, while generalization to unseen transitions is crucial to overall performance as they account for the majority of recommendations. However, autoregressive generative recommendation (AGR) models based on semantic IDs (SIDs) suffer from insufficient transition pattern (TP) memorization due to weaker item discrimination, while the prevalence and generally poor prediction performance of unseen transitions call for stronger generalization. To this end, we propose \textbf{\mymodel}, comprising a base model \textbf{\mymodelbase} and a lightweight, plug-and-play collaborative retrieval-augmented recommendation module \textbf{\crar}. In \mymodelbase, we encode user histories with textual soft tokens and bidirectional attention, then condense them into a global semantic interest via dynamic single-query aggregation and semantic contrastive learning for TP generalization. Guided by this interest, the decoder uses causal attention with recent item SIDs as its conditional prefix to focus on modeling local collaborative transitions for TP memorization. Furthermore, to explicitly leverage collaborative knowledge, \crar organizes each training sample's semantic interest, target item, and model predictions into a collaborative memory bank. It performs local and global retrieval, expands the candidate space, and adaptively integrates collaborative preferences based on relevance, reliability, and prediction confidence to refine predictions. Through unified modeling of TP memorization and generalization, \mymodel outperforms 26 baselines across 4 datasets, achieving a 26.4\% relative gain in N@10 over the strongest baseline.  \href{https://anonymous.4open.science/r/AllRec_TMGRec-8C06/}{\textcolor[HTML]{C65D00}{Click here for code}}

\end{abstract}

\keywords{Generative Recommendation, Memorization, Generalization, Transition Patterns, Contrastive Learning, Retrieval Augmentation}

\maketitle

\section{Introduction}
As online information grows rapidly, recommender systems have become a key technology for alleviating information overload and helping users quickly discover content of interest. They are widely used in e-commerce \cite{BillionScale,IU4Rec}, local services \cite{NEON,OneLoc}, and social media platforms \cite{NxtPost,AffectiveSignals}, improving user experience \cite{SAQRec,SurrogateUX} and helping platforms improve user retention and business conversion \cite{UserFatigue,STAN}.

Traditional methods based on item IDs (IIDs) typically learn item representations and model user interests to identify items that best match user preferences \cite{SASRec,BERT4Rec,DuoRec,HSTU,ReaRec,REDS}. However, IIDs lack explicit semantics, limiting knowledge sharing across similar items \cite{BetterGenSID,TIGER}. Recently, SID-based AGR models have attracted widespread attention. They encode item content into discrete SIDs and perform recommendation via autoregressive generation \cite{TIGER,LETTER,ETEGRec,LC-Rec,OMG}. Unlike IIDs, SIDs naturally establish semantic relationships among items through shared tokens, thereby enhancing cross-item knowledge sharing and generalization \cite{TIGER,LETTER,BetterGenSID}.

However, representing items as several shared tokens can weaken item-level discriminability and hinder memorization of transition patterns (TPs) between specific items. Here, a TP refers to the directed transition from the last interacted item to the target item. Intuitively, IIDs favor TP memorization due to their item-level discriminability, whereas SIDs favor generalization through shared semantics.

\begin{figure}
    \centering
    \includegraphics[width=1\linewidth]{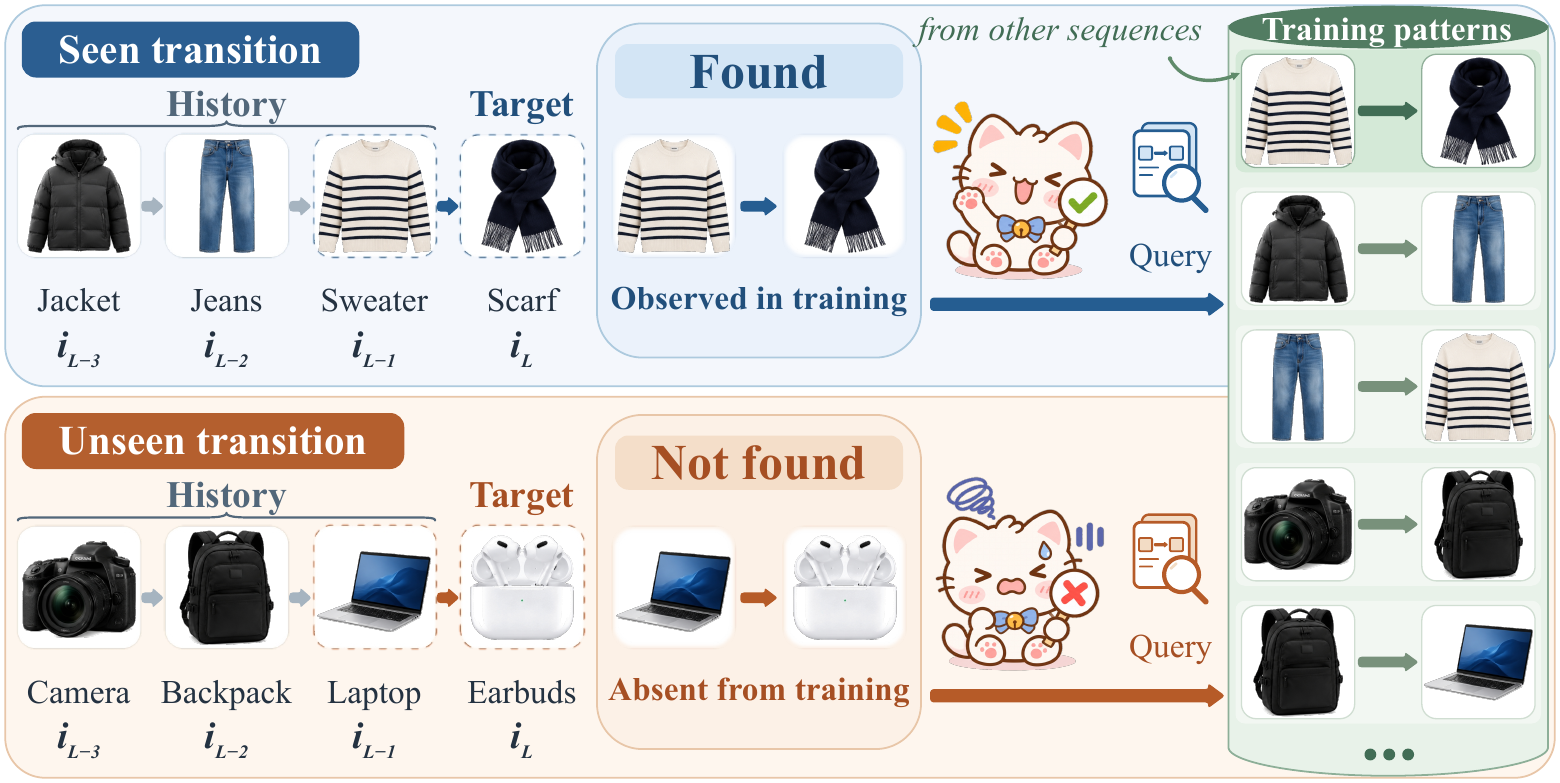}
    \caption{Illustration of seen and unseen transition patterns.}
    \label{fig:transition_pattern_illustration}
\end{figure}

\begin{figure*}[htp]
    \centering
    \includegraphics[width=1\linewidth]{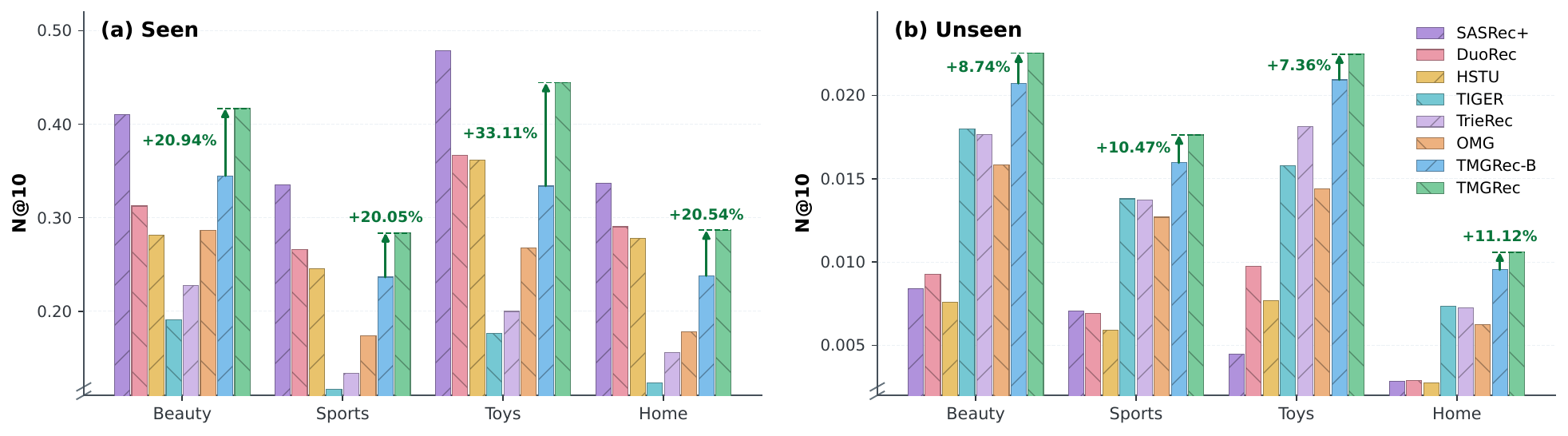}
   \caption{N@10 performance comparison of different models on Seen and Unseen transitions across four datasets.}
    \label{fig:seen_unseen_transition_ndcg10}
\end{figure*}

To investigate this, we divide test samples into two groups, Seen and Unseen, according to whether their directed transitions appear in the training set, as illustrated in \Cref{fig:transition_pattern_illustration}, thereby assessing TP memorization and generalization, respectively. As shown in \Cref{fig:seen_unseen_transition_ndcg10}, IID-based models (SASRec+ \cite{SASRec}, DuoRec \cite{DuoRec}, and HSTU \cite{HSTU}) clearly outperform the SID-based AGR model TIGER \cite{TIGER} in TP memorization, while TIGER exhibits better generalization. Notably, OMG \cite{OMG} combines IIDs with SIDs, improving memorization at the expense of generalization. Moreover, the IID embedding table grows linearly with the number of items. 
Existing studies tend to focus on enhancing generalization \cite{TIGER,VQ-Rec,RPG,LIGER,BetterGenSID}, yet pay less attention to the value of memorization. Although seen transitions account for only a small proportion of recommendations (Table~\ref{tab:dataset_statistics}), their prediction accuracy is remarkably high (Figure~\ref{fig:seen_unseen_transition_ndcg10}), making TP memorization particularly valuable for accurate recommendation and business conversion \cite{MQSATED,MemGenGR,BillionScale}. In contrast, unseen transitions account for the vast majority of recommendations but exhibit much lower prediction accuracy, making stronger TP generalization crucial to improving overall recommendation performance. Therefore, our work aims to address insufficient TP memorization in AGR while further improving generalization.

To this end, we propose \mymodel, an AGR framework that unifies the modeling of TP memorization and generalization, comprising a base model \mymodelbase and a lightweight, plug-and-play collaborative retrieval-augmented recommendation module \crar.

In \mymodelbase, we encode the full history with textual soft tokens and a bidirectional Transformer to model global semantic interest from fine-grained semantics. Inspired by Q-Former \cite{BLIP-2}, we develop a context condensation block that integrates dynamic single-query aggregation and semantic contrastive learning \cite{DuoRec,MCLSR,CLA-Rec} to reduce computational costs, improve memory storage and retrieval efficiency \cite{LightRec}, and mitigate interference from less relevant historical context \cite{RecDenoiser,PMAN}. This block creates an information bottleneck between the encoder and decoder to extract a compact global semantic interest for TP generalization. Guided by this interest, the decoder uses causal attention with the SIDs of recently interacted items as its conditional prefix to focus on modeling local collaborative transitions for TP memorization.

However, \mymodelbase lacks an explicit mechanism to reuse historical collaborative experience to further enhance TP memorization and generalization, and may overlook valuable collaborative preferences and promising candidate items associated with similar interests. To address these limitations, we further design \crar to explicitly leverage collaborative memories. Conventional RAG targets knowledge-intensive text generation by conditioning on retrieved external textual knowledge \cite{RAG}. In contrast, recommender systems rely more on collaborative knowledge from historical interactions \cite{ItemRAG}, limiting the direct reuse of knowledge bases, query encoders, and document encoders designed for textual retrieval \cite{DPR,RETRO}. Moreover, training a separate query encoder incurs additional training costs, while incorporating retrieved knowledge into the decoding context increases inference overhead, making low-latency inference challenging \cite{ETUDE,Serenade}.
Accordingly, \crar incorporates three key designs: 
\textbf{(1) Collaborative Memory Construction:} We construct a collaborative memory bank from training samples \cite{MASR,RaSeRec}, organizing semantic interests, target items, and model-generated candidates into structured memories for efficient storage and retrieval. 
\textbf{(2) Collaborative Memory Retrieval:} We use the condensed semantic interest as the query and construct each memory's retrieval key by combining its semantic interest with the semantic representation of its target item. This design eliminates the need for separately trained query and memory encoders. We further retrieve memories locally and globally to enhance TP memorization and generalization, respectively.
\textbf{(3) Collaborative Memory Augmentation:} To avoid substantial overhead, we use retrieved memories to expand the candidate set and combine relevance, reliability, and prediction confidence derived from inverse perplexity to adaptively refine candidate predictions with collaborative preferences. The memory bank is built offline after training, and \crar is applied only at inference without additional training.

Our contributions are summarized as follows:
\begin{itemize}[leftmargin=*]
\item We empirically reveal significant limitations of SID-based AGR in TP memorization and highlight the importance of further improving TP generalization, considering the poor prediction accuracy and overwhelming prevalence of unseen transitions.
    \item We propose \mymodelbase to unify the modeling of TP memorization and generalization by modeling local collaborative transitions and global semantic interests, respectively.
\item We further propose a lightweight, plug-and-play \crar module to enhance both capabilities through collaborative memory construction, local and global retrieval, candidate expansion, and adaptive preference integration.
\item Extensive experiments demonstrate \mymodel's superior overall performance and strong memorization and generalization capabilities, and confirm the effectiveness of its key components and \crar's plug-and-play capability.
\end{itemize}

\section{Methodology}
\begin{figure*}[t]
    \centering
    \includegraphics[width=\textwidth]{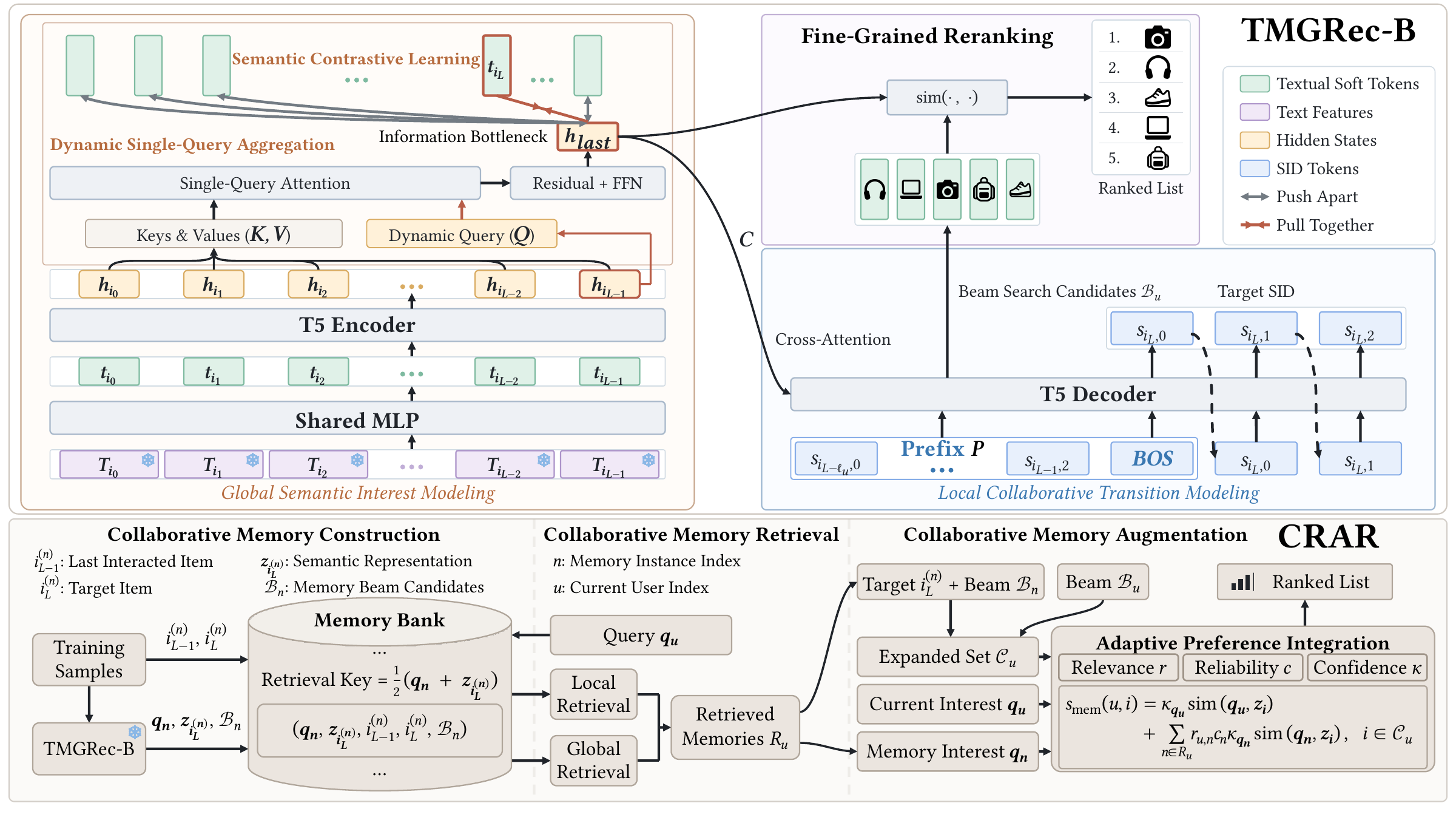}
    \caption{Overview of \mymodel.}
    \label{fig:model_architecture}
\end{figure*}

Given a user's chronological interaction sequence $(i_0,i_1,\ldots,i_{L-1})$, \mymodel aims to predict the next item $i_L$. As shown in \Cref{fig:model_architecture}, \mymodel consists of a base generative model \mymodelbase and a collaborative retrieval-augmented recommendation module \crar.

\subsection{Tokenization}
We use RQ-KMeans \cite{QARM,OneRec,OneRec-V1} for coarse-to-fine residual quantization of each item's textual feature $\bm{T}_i$ and append a disambiguation token to resolve collisions, producing an $m$-token SID $s_i=(s_{i,0},s_{i,1},\ldots,s_{i,m-1})$.

\subsection{ \mymodelbase}
\subsubsection{\textbf{Global Semantic Interest Modeling}}
We freeze each item's pretrained textual feature $\bm{T}_i$ \cite{Sentence-T5} to preserve its fine-grained semantics, then project it into the model's collaborative representation space to obtain a textual soft token $\bm{t}_i$, thereby promoting knowledge sharing and generalization:
\begin{equation}
\bm{t}_i = f(\bm{T}_i),
\end{equation}
where $f(\cdot)$ denotes a shared MLP. We then use a bidirectional Transformer to model contextual relations among historical items:
\begin{equation}
\begin{aligned}
\bm{H}^{(0)} &= [\bm{t}_{i_0},\ldots,\bm{t}_{i_{L-1}}],\\
\bm{H} &= \operatorname{BiTransformer}(\bm{H}^{(0)}),
\end{aligned}
\end{equation}
where $\bm{H}$ denotes the output hidden states.

Conventional encoder-decoder models use all hidden states as decoder context \cite{TIGER,ETEGRec,EAGER,OMG,CARD}, increasing cross-attention overhead and inference latency \cite{CAUSE,MIMN} while potentially introducing interference from less relevant history \cite{RecDenoiser,PMAN}. Moreover, multiple hidden states hinder unified user interest modeling and efficient storage and retrieval \cite{CAUSE,MIMN}. Inspired by Q-Former \cite{BLIP-2}, we design a Context Condensation Block (CCB) that integrates dynamic single-query aggregation (DSQA) and semantic contrastive learning. DSQA creates an information bottleneck to condense the full context into a compact global semantic interest representation, while semantic contrastive learning guides the aggregation of prediction-relevant semantic interest cues.

\textbf{Dynamic Single-Query Aggregation.}
CCB derives a single dynamic query $\bm{Q}$ from the last hidden state $\bm{H}_{L-1,:}$ and keys $\bm{K}$ and values $\bm{V}$ from the full sequence $\bm{H}$. For head $r$, single-query attention aggregates historical information as follows:
\begin{equation}
\bm{O}^{(r)}
=
\operatorname{softmax}\left(
\bm{Q}^{(r)}(\bm{K}^{(r)})^{\mathrm{T}}
+\bm{B}^{(r)}_{L-1,:}
\right)\bm{V}^{(r)},
\end{equation}
where $\bm{B}^{(r)}_{L-1,:}$ denotes the relative position bias in T5. We then combine the head outputs and apply residual connections and an FFN to obtain the condensed global semantic interest $\bm{h}_{\mathrm{last}}$. By condensing the full sequence into a single vector, CCB creates an information bottleneck between the encoder and decoder. The resulting decoder context $\bm{C}$ is defined as
\begin{equation}
\bm{C}=[\bm{h}_{\mathrm{last}}].
\end{equation}

\textbf{Semantic Contrastive Learning.} We employ semantic contrastive learning to guide context condensation, encouraging the aggregation of prediction-relevant semantic interest cues at the information bottleneck. Specifically, we $L_2$-normalize $\bm{h}_{\mathrm{last}}$ and $f(\bm{T}_i)$ to obtain $\bm{q}_u$ and $\bm{z}_i$, respectively, and define the contrastive objective:
\begin{equation}
\mathcal{L}_{\mathrm{cl}}
=
-\log
\frac{
\exp\left(\operatorname{sim}(\bm{q}_u,\bm{z}_{i_L})/\tau_{\mathrm{cl}}\right)
}{
\displaystyle\sum_{j\in\mathcal{I}}
\exp\left(\operatorname{sim}(\bm{q}_u,\bm{z}_j)/\tau_{\mathrm{cl}}\right)
},
\end{equation}
where $\mathcal{I}$ denotes the item set, $\tau_{\mathrm{cl}}$ is the temperature, and $\operatorname{sim}(\cdot,\cdot)$ denotes cosine similarity. This objective enhances the discriminative power and semantic generalization of the global interest representation.

\subsubsection{\textbf{Local Collaborative Transition Modeling}}
Global semantic interest captures fine-grained semantic preferences but does not explicitly model local collaborative transitions. We therefore use the SIDs of recent history items as the decoder's conditional prefix, allowing the decoder to focus on modeling local collaborative transitions through causal attention for TP memorization.

Specifically, we construct the decoder's conditional prefix as follows:
\begin{equation}
\bm{P}=[s_{i_{L-\ell_u}};\ldots;s_{i_{L-1}};\mathrm{BOS}],
\end{equation}
where $\ell_u$ denotes the local history window length, typically much smaller than $L$. Conditioned on $\bm{P}$ and guided by $\bm{C}$, the decoder models local collaborative transitions between items and autoregressively generates the target SID:
\begin{equation}
P(s_{i_L}\mid\bm{P},\bm{C})
=
\prod_{k=0}^{m-1}
P\left(s_{i_L,k}\mid s_{i_L,<k},\bm{P},\bm{C}\right).
\end{equation}
During training, we average the token-level cross-entropy over the target SID to obtain the generation loss:
\begin{equation}
\mathcal{L}_{\mathrm{gen}}
=
-\frac{1}{m}
\sum_{k=0}^{m-1}
\log P\left(s_{i_L,k}\mid s_{i_L,<k},\bm{P},\bm{C}\right).
\end{equation}

\subsubsection{\textbf{Optimization Objective}}
Finally, we combine $\mathcal{L}_{\mathrm{gen}}$ and $\mathcal{L}_{\mathrm{cl}}$ to obtain the overall optimization objective:
\begin{equation}
\mathcal{L}
=
\mathcal{L}_{\mathrm{gen}}
+
\mathcal{L}_{\mathrm{cl}}.
\end{equation}

\subsubsection{\textbf{Inference}}
We generate a candidate set $\mathcal{B}_u$ via beam search and rerank candidates by fine-grained semantic similarity:
\begin{equation}
s_{\mathrm{text}}(u,i)
=
\operatorname{sim}(\bm{q}_u,\bm{z}_i),
\quad i\in\mathcal{B}_u.
\end{equation}

\subsection{\crar}
However, \mymodelbase primarily relies on collaborative knowledge implicitly encoded in its parameters \cite{RaSeRec} and lacks an explicit mechanism to retrieve and reuse fine-grained collaborative experience from historical interactions \cite{MASR,RaSeRec,ReAd}. As a result, it struggles to fully exploit collaborative experience from the same transition origin to reinforce memorization and from different transition origins with similar semantic interests to promote generalization. Moreover, it may overlook valuable collaborative preferences and promising candidates associated with similar historical interests.

To this end, we propose a collaborative retrieval augmentation method driven by semantic interests. We construct a collaborative memory bank and retrieve relevant memories locally and globally to enhance TP memorization and generalization, respectively. We then use these memories to expand the candidate set and adaptively refine predictions, without additional training or autoregressive decoding.

\subsubsection{\textbf{Collaborative Memory Construction}}
To facilitate collaborative knowledge retrieval and reuse, we convert training samples into retrievable collaborative memories \cite{MASR,RaSeRec,ReAd,D2K}. For each training sample $n$, we use the trained model to obtain the interest representation $\bm{q}_n$, target item semantic representation $\bm{z}_{i_L^{(n)}}$, and generated candidate set $\mathcal{B}_n$. We store them with the last history item $i_{L-1}^{(n)}$ and target item $i_L^{(n)}$ to construct the collaborative memory bank:
\begin{equation}
\mathcal{M}
=
\left\{
(\bm{q}_n,\bm{z}_{i_L^{(n)}},
i_{L-1}^{(n)},i_L^{(n)},\mathcal{B}_n)
\right\}_{n=0}^{N-1},
\end{equation}
where $N$ is the number of training samples. Target items provide actual interaction experience, while generated candidates reflect learned collaborative patterns and suggest promising items for recommendation.

\subsubsection{\textbf{Collaborative Memory Retrieval}}
To prioritize relevant memories, we use $\bm{q}_u$ as the query, form each memory's retrieval key by averaging its interest and target-item semantic representations, and compute its relevance as follows:
\begin{equation}\label{eq:retrieval_relevance}
\tilde{r}_{u,n}
=
\operatorname{sim}\left(
\bm{q}_u,
\frac{\bm{q}_n+\bm{z}_{i_L^{(n)}}}{2}
\right).
\end{equation}
We perform local and global retrieval to enhance memorization and generalization, respectively. Local retrieval focuses on memories sharing the same local interest, while global retrieval explores the entire memory bank for broader collaborative knowledge. Both branches retain memories with $\tilde{r}_{u,n}>\delta$ and select up to $K_{\mathrm{local}}$ local and $K_{\mathrm{global}}$ global memories, ranked by relevance:
\begin{equation}
\begin{aligned}
R_u^{\mathrm{local}}
&=
\operatorname{TopK}_{K_{\mathrm{local}}}
\left(
\left\{n \mid i_{L-1}^{(n)}=i_{L-1},\ 
\tilde{r}_{u,n}>\delta\right\}
\right),\\
R_u^{\mathrm{global}}
&=
\operatorname{TopK}_{K_{\mathrm{global}}}
\left(
\left\{n \mid \tilde{r}_{u,n}>\delta\right\}
\right),\\
R_u
&=
R_u^{\mathrm{local}}\uplus R_u^{\mathrm{global}}.
\end{aligned}
\end{equation}
Global retrieval can be efficiently performed via approximate search with a FAISS IVF index \cite{Faiss,FAISSRec}.

\subsubsection{\textbf{Collaborative Memory Augmentation}}
To leverage actual interactions and model predictions associated with similar interests, we expand the candidate space using the target items and generated candidates stored in retrieved memories:
\begin{equation}
\mathcal{C}_u
=
\mathcal{B}_u
\cup
\{i_L^{(n)}\mid n\in R_u\}
\cup
\bigcup_{n\in R_u}\mathcal{B}_n,
\end{equation}
where $\mathcal{C}_u$ denotes the expanded candidate set.

We further leverage candidate-item preferences implied by retrieved memory interests to refine recommendation through an adaptive memory interest augmentation mechanism. This mechanism assigns dynamic weights based on memory relevance, reliability, and prediction confidence to modulate each interest's influence on candidate prediction.

First, we quantify memory relevance to prioritize collaborative evidence that better aligns with the current interest:
\begin{equation}
r_{u,n}
=
\operatorname{clip}\left(
\operatorname{mean}\left(
\operatorname{sim}(\bm{q}_u,\bm{q}_n),
\operatorname{sim}(\bm{q}_u,\bm{z}_{i_L^{(n)}})
\right),
0,1
\right).
\end{equation}

Second, memory relevance alone does not guarantee that a memory faithfully reflects its underlying preference. We therefore assess memory reliability by measuring the consistency between the memory interest and the target item's semantic representation, with higher consistency indicating greater reliability:
\begin{equation}
c_n
=
\operatorname{clip}\left(
\operatorname{sim}(\bm{q}_n,\bm{z}_{i_L^{(n)}}),
0,1
\right).
\end{equation}

Finally, even highly relevant and reliable memories may exhibit ambiguous candidate preferences. We therefore compute a preference distribution over the candidate set for each interest, quantify its uncertainty using entropy, and derive inverse perplexity from entropy to measure prediction confidence, assigning greater weight to interests with clearer preferences:

\begin{equation}
\begin{aligned}
p_{v,i}
&=
\frac{
\exp(\operatorname{sim}(\bm{v},\bm{z}_i)/\tau_e)
}{
\sum_{j\in\mathcal{C}_u}
\exp(\operatorname{sim}(\bm{v},\bm{z}_j)/\tau_e)
},\\
H(\bm{p}_v)
&=
-\sum_{i\in\mathcal{C}_u}p_{v,i}\log p_{v,i},\\
\kappa_v
&=
\exp\left(-H(\bm{p}_v)\right)
\in\left[\frac{1}{|\mathcal{C}_u|},1\right],
\\
&\quad
\bm{v}\in\{\bm{q}_u\}\cup\{\bm{q}_n\mid n\in R_u\},
\end{aligned}
\end{equation}
where $\tau_e$ is the temperature of the preference distribution.

Building on this complementary multi-dimensional evaluation, we adaptively integrate current user preferences and relevant historical collaborative preferences into a unified candidate assessment:
\begin{equation}
\begin{aligned}
s_{\mathrm{mem}}(u,i)
&=
\kappa_{\bm{q}_u}\operatorname{sim}(\bm{q}_u,\bm{z}_i)\\
&\quad+
\sum_{n\in R_u}
r_{u,n}c_n\kappa_{\bm{q}_n}
\operatorname{sim}(\bm{q}_n,\bm{z}_i),
\quad i\in\mathcal{C}_u.
\end{aligned}
\end{equation}
We rank candidates in descending order to obtain the final recommendation list.

\section{Experiments}
\subsection{Experimental Setup}
\noindent\textbf{Datasets.}
We conduct extensive experiments on three Amazon datasets~\cite{UpsandDowns}: Beauty, Sports, and Toys, and further evaluate scalability on Home, a larger dataset from the same collection. Following previous studies~\cite{SASRec,S3-Rec,TIGER,RPG}, we adopt the same data preprocessing protocol and the leave-one-out splitting strategy. We construct training samples using a sliding window.

\noindent\textbf{Baselines.}
We compare \mymodel with 26 representative baseline models, grouped into two categories:
\begin{itemize}[leftmargin=*, nosep]
    \item \textbf{IID-based:}
    SASRec \cite{SASRec}, SASRec+ \cite{SASRec}, BERT4Rec \cite{BERT4Rec}, S\textsuperscript{3}-Rec \cite{S3-Rec}, DuoRec \cite{DuoRec}, MASR \cite{MASR}, MMSR \cite{MMSR}, AdaRetrieval \cite{AdaRetrieval}, HSTU \cite{HSTU}, RaSeRec \cite{RaSeRec}, ReaRec \cite{ReaRec}, ManCAR \cite{ManCAR}, ReAd \cite{ReAd}, and REDS \cite{REDS}.
    \item \textbf{SID-based:}
    VQ-Rec \cite{VQ-Rec}, TIGER \cite{TIGER}, LETTER \cite{LETTER}, EAGER \cite{EAGER}, MQL4GRec \cite{MQL4GRec}, RPG \cite{RPG}, DiffGRM \cite{DiffGRM}, MACRec \cite{MACRec}, OMG \cite{OMG}, TrieRec \cite{TrieRec}, CARD \cite{CARD}, and LLaDARec \cite{LLaDA-Rec}.
\end{itemize}
SASRec+ is a variant of SASRec that replaces the original binary cross-entropy loss with a contrastive learning loss.

\noindent\textbf{Evaluation Setting.}
Following previous studies~\cite{SASRec,DuoRec,ED2,GenSAR}, we adopt NDCG@K (N@K) and Hit Rate@K (H@K) as evaluation metrics. All models are evaluated using the checkpoint that achieves the best N@10 on the validation set.

\noindent\textbf{Implementation Details.}
We use Sentence-T5-base~\cite{Sentence-T5} to extract item textual features and quantize them using 3 codebooks of size 256. Both the encoder and decoder employ 3 Transformer layers with 6 attention heads, a hidden dimension of 128, a feed-forward dimension of 512, and a dropout rate of 0.1. The maximum history length is set to 20. The conditional prefix length $\ell_u$ is set to 1. We train the model with AdamW for up to 150 epochs, using a batch size of 256, a learning rate of $3\times10^{-4}$, and an early-stopping patience of 20. During inference, the beam width is set to 10. For \crar, we construct the collaborative memory bank offline using the trained model, without additional training. The remaining key hyperparameters, $\tau_{\mathrm{cl}}$, $\delta$, $K_{\mathrm{local}}$, and $K_{\mathrm{global}}$, are determined based on the sensitivity analysis in Appendix~\ref{app:hyperparameter}.

\begin{table*}[t]
    \centering
    \caption{Performance comparison. Results of our methods are in bold, and the best baseline results are underlined. The last two rows report the relative improvements of \mymodel over \mymodelbase and the best baseline, respectively. Paired $t$-tests show that \mymodel significantly outperforms the best baseline ($p<0.05$).}
    \label{tab:overall_performance}

    \begingroup
    \renewcommand{\arraystretch}{0.8}
    \setlength{\tabcolsep}{0.65mm}
    \resizebox{\linewidth}{!}{%
    \begin{tabular}{@{}l*{16}{r}@{}}
        \toprule
        \multicolumn{1}{c}{\textbf{Model}}
        & \multicolumn{4}{c}{\textbf{Beauty}}
        & \multicolumn{4}{c}{\textbf{Sports}}
        & \multicolumn{4}{c}{\textbf{Toys}}
        & \multicolumn{4}{c}{\textbf{Home}} \\
        \cmidrule(l){2-5}
        \cmidrule(l){6-9}
        \cmidrule(l){10-13}
        \cmidrule(l){14-17}
        & N@5 & N@10 & H@5 & H@10
        & N@5 & N@10 & H@5 & H@10
        & N@5 & N@10 & H@5 & H@10
        & N@5 & N@10 & H@5 & H@10 \\
        \midrule
        \multicolumn{17}{c}{\textit{IID-based Models}} \\
        \midrule

        SASRec
        & 0.0167 & 0.0256 & 0.0329 & 0.0604
        & 0.0110 & 0.0161 & 0.0214 & 0.0375
        & 0.0207 & 0.0294 & 0.0409 & 0.0680
        & 0.0063 & 0.0087 & 0.0122 & 0.0197 \\

        SASRec+
        & 0.0360 & 0.0430 & 0.0508 & 0.0725
        & 0.0195 & 0.0239 & 0.0285 & 0.0421
        & 0.0372 & 0.0427 & 0.0509 & 0.0681
        & 0.0126 & 0.0149 & 0.0173 & 0.0243 \\

        BERT4Rec
        & 0.0124 & 0.0170 & 0.0199 & 0.0343
        & 0.0063 & 0.0089 & 0.0104 & 0.0186
        & 0.0107 & 0.0149 & 0.0175 & 0.0307
        & 0.0031 & 0.0043 & 0.0048 & 0.0084 \\

        S\textsuperscript{3}-Rec
        & 0.0199 & 0.0273 & 0.0312 & 0.0541
        & 0.0121 & 0.0162 & 0.0192 & 0.0321
        & 0.0161 & 0.0215 & 0.0262 & 0.0429
        & 0.0065 & 0.0087 & 0.0107 & 0.0173 \\

        DuoRec
        & 0.0274 & 0.0354 & 0.0476 & 0.0722
        & 0.0154 & 0.0202 & 0.0272 & 0.0422
        & 0.0308 & 0.0385 & 0.0561 & 0.0800
        & 0.0107 & 0.0132 & 0.0180 & 0.0257 \\

        MASR
        & 0.0244 & 0.0322 & 0.0373 & 0.0617
        & 0.0122 & 0.0161 & 0.0193 & 0.0316
        & 0.0231 & 0.0298 & 0.0361 & 0.0571
        & 0.0064 & 0.0085 & 0.0103 & 0.0169 \\

        MMSR 
        & 0.0301 & 0.0359 & 0.0429 & 0.0612 
        & 0.0156 & 0.0195 & 0.0226 & 0.0347 
        & 0.0309 & 0.0366 & 0.0422 & 0.0599 
        & 0.0061& 0.0079& 0.0095& 0.0149 \\

        AdaRetrieval
        & 0.0249 & 0.0333 & 0.0477 & 0.0738
        & 0.0148 & 0.0201 & 0.0285 & \underline{0.0452}
        & 0.0294 & 0.0380 & \underline{0.0576} & \underline{0.0845}
        & 0.0094 & 0.0122 & 0.0177 & 0.0263 \\

        HSTU
        & 0.0228 & 0.0312 & 0.0443 & 0.0703
        & 0.0132 & 0.0182 & 0.0251 & 0.0407
        & 0.0282 & 0.0362 & 0.0548 & 0.0797
        & 0.0098 & 0.0126 & 0.0186 & 0.0275 \\

        RaSeRec
        & 0.0288 & 0.0370 & 0.0461 & 0.0715
        & 0.0171 & 0.0215 & 0.0273 & 0.0410
        & 0.0339 & 0.0434 & 0.0529 & 0.0826
        & 0.0115 & 0.0140 & 0.0180 & 0.0257 \\

        ReaRec
        & 0.0235 & 0.0302 & 0.0357 & 0.0566
        & 0.0089 & 0.0115 & 0.0139 & 0.0219
        & 0.0277 & 0.0346 & 0.0420 & 0.0635
        & 0.0062 & 0.0078 & 0.0093 & 0.0141 \\

        ManCAR
        & 0.0159 & 0.0232 & 0.0267 & 0.0496
        & 0.0101 & 0.0143 & 0.0169 & 0.0301
        & 0.0196 & 0.0270 & 0.0345 & 0.0572
        & 0.0111 & 0.0132 & 0.0180 & 0.0247 \\

        ReAd
        & 0.0242 & 0.0311 & 0.0412 & 0.0624
        & 0.0121 & 0.0152 & 0.0204 & 0.0300
        & 0.0298 & 0.0375 & 0.0546 & 0.0785
        & 0.0088 & 0.0106 & 0.0146 & 0.0200 \\

        REDS
        & 0.0276 & 0.0349 & 0.0461 & 0.0689
        & 0.0127 & 0.0161 & 0.0210 & 0.0318
        & 0.0323 & 0.0411 & 0.0575 & 0.0843
        & 0.0101 & 0.0122 & 0.0164 & 0.0228 \\

        \midrule
        \multicolumn{17}{c}{\textit{SID-based Models}} \\
        \midrule

        VQ-Rec
        & 0.0263 & 0.0351 & 0.0457 & 0.0729
        & 0.0133 & 0.0173 & 0.0241 & 0.0366
        & 0.0274 & 0.0366 & 0.0497 & 0.0784
        & 0.0091 & 0.0116 & 0.0166 & 0.0241 \\

        TIGER
        & 0.0256 & 0.0329 & 0.0386 & 0.0611
        & 0.0150 & 0.0191 & 0.0236 & 0.0364
        & 0.0219 & 0.0287 & 0.0347 & 0.0558
        & 0.0093 & 0.0115 & 0.0142 & 0.0210 \\

        LETTER
        & 0.0282 & 0.0352 & 0.0423 & 0.0640
        & 0.0162 & 0.0204 & 0.0251 & 0.0376
        & 0.0244 & 0.0302 & 0.0377 & 0.0556
        & 0.0085 & 0.0110 & 0.0129 & 0.0206 \\

        EAGER
        & 0.0313 & 0.0373 & 0.0461 & 0.0648
        & 0.0147 & 0.0188 & 0.0222 & 0.0350
        & 0.0322 & 0.0383 & 0.0460 & 0.0648
        & 0.0096 & 0.0116 & 0.0142 & 0.0205 \\

        MQL4GRec
        & 0.0302 & 0.0379 & 0.0449 & 0.0688
        & 0.0179 & 0.0229 & 0.0280 & 0.0435
        & 0.0279 & 0.0353 & 0.0433 & 0.0663
        & 0.0117 & 0.0152 & 0.0177 & \underline{0.0286} \\

        RPG
        & \underline{0.0372} & \underline{0.0447} & \underline{0.0529} & \underline{0.0758}
        & \underline{0.0200} & \underline{0.0242} & \underline{0.0295} & 0.0429
        & \underline{0.0372} & \underline{0.0461} & 0.0545 & 0.0821
        & \underline{0.0134} & \underline{0.0161} & \underline{0.0193} & 0.0277 \\

        DiffGRM
        & 0.0248 & 0.0307 & 0.0369 & 0.0553
        & 0.0119 & 0.0158 & 0.0186 & 0.0307
        & 0.0200 & 0.0248 & 0.0307 & 0.0454
        & 0.0071 & 0.0091 & 0.0107 & 0.0170 \\

        LLaDARec
        & 0.0307 & 0.0379 & 0.0447 & 0.0672
        & 0.0144 & 0.0189 & 0.0229 & 0.0370
        & 0.0272 & 0.0353 & 0.0430 & 0.0681
        & 0.0067 & 0.0089 & 0.0110 & 0.0177 \\

        MACRec
        & 0.0288 & 0.0356 & 0.0426 & 0.0635
        & 0.0153 & 0.0196 & 0.0237 & 0.0371
        & 0.0228 & 0.0300 & 0.0355 & 0.0581
        & 0.0082 & 0.0107 & 0.0126 & 0.0205 \\

        CARD
        & 0.0298 & 0.0367 & 0.0449 & 0.0664
        & 0.0147 & 0.0194 & 0.0235 & 0.0381
        & 0.0245 & 0.0316 & 0.0379 & 0.0602
        & 0.0083 & 0.0109 & 0.0132 & 0.0214 \\

        TrieRec
        & 0.0286 & 0.0357 & 0.0431 & 0.0652
        & 0.0156 & 0.0198 & 0.0244 & 0.0373
        & 0.0259 & 0.0327 & 0.0397 & 0.0606
        & 0.0101 & 0.0125 & 0.0153 & 0.0227 \\

        OMG
        & 0.0321 & 0.0391 & 0.0457 & 0.0676
        & 0.0169 & 0.0210 & 0.0258 & 0.0383
        & 0.0284 & 0.0348 & 0.0419 & 0.0619
        & 0.0101 & 0.0124 & 0.0149 & 0.0220 \\

        \midrule

        \textbf{\mymodelbase}
        & \textbf{0.0410} & \textbf{0.0486} & \textbf{0.0618} & \textbf{0.0850}
        & \textbf{0.0229} & \textbf{0.0273} & \textbf{0.0349} & \textbf{0.0483}
        & \textbf{0.0382} & \textbf{0.0462} & \textbf{0.0607} & \textbf{0.0852}
        & \textbf{0.0148} & \textbf{0.0177} & \textbf{0.0223} & \textbf{0.0313} \\

        \textbf{\mymodel}
        & \textbf{0.0454} & \textbf{0.0565} & \textbf{0.0672} & \textbf{0.1013}
        & \textbf{0.0248} & \textbf{0.0313} & \textbf{0.0381} & \textbf{0.0583}
        & \textbf{0.0461} & \textbf{0.0565} & \textbf{0.0737} & \textbf{0.1059}
        & \textbf{0.0162} & \textbf{0.0205} & \textbf{0.0251} & \textbf{0.0385} \\

        \midrule
        \textbf{vs. Base}
        & \increasedelta{10.7\%} & \increasedelta{16.2\%} & \increasedelta{8.7\%} & \increasedelta{19.2\%}
        & \increasedelta{8.1\%} & \increasedelta{14.7\%} & \increasedelta{9.4\%} & \increasedelta{20.7\%}
        & \increasedelta{20.9\%} & \increasedelta{22.4\%} & \increasedelta{21.4\%} & \increasedelta{24.3\%}
        & \increasedelta{9.2\%} & \increasedelta{15.7\%} & \increasedelta{12.3\%} & \increasedelta{23.0\%} \\

        \textbf{vs. Best}
        & \increasedelta{22.0\%} & \increasedelta{26.4\%} & \increasedelta{27.1\%} & \increasedelta{33.7\%}
        & \increasedelta{24.1\%} & \increasedelta{29.2\%} & \increasedelta{29.4\%} & \increasedelta{29.0\%}
        & \increasedelta{24.0\%} & \increasedelta{22.7\%} & \increasedelta{28.0\%} & \increasedelta{25.3\%}
        & \increasedelta{20.6\%} & \increasedelta{27.3\%} & \increasedelta{30.2\%} & \increasedelta{34.5\%} \\

        \bottomrule
    \end{tabular}%
    }
    \endgroup
\end{table*}

\subsection{Overall Performance}
As shown in Table~\ref{tab:overall_performance}, TIGER, LETTER, CARD, and TrieRec consistently underperform the IID-based SASRec+ across the four datasets. OMG \cite{OMG} improves overall performance by augmenting SIDs with IIDs to incorporate item-level collaborative signals. RPG \cite{RPG} achieves the best overall performance among the baselines by substantially enhancing semantic expressiveness through longer SIDs and adopting item-level modeling. In contrast, \mymodelbase jointly models global semantic interest and local collaborative transitions for both TP memorization and generalization, outperforming all baselines across all datasets and metrics with an average relative N@10 gain of 7.9\%. Furthermore, \crar harnesses collaborative memories to expand the candidate space and guide candidate assessment with additional collaborative preferences, thereby enhancing both target item discovery and prediction accuracy. Consequently, \mymodel achieves average relative N@10 gains of 17.2\% and 26.4\% over \mymodelbase and the best baseline, respectively.

\subsection{Ablation Study}
\noindent\textbf{Ablation of \mymodelbase.}
As shown in Table~\ref{tab:base_ablation}, dynamic single-query aggregation consistently improves performance while condensing the context, suggesting that less relevant information in the full context may obscure key interests. Semantic contrastive learning improves overall performance by trading some memorization for substantial generalization gains. The encoder's global semantic interest facilitates TP generalization by capturing fine-grained semantic preferences, whereas the decoder's conditional prefix strengthens TP memorization by explicitly modeling collaborative dependencies between recent interactions and the target item. Moreover, fine-grained semantic reranking benefits unseen transition prediction but weakens memorization of seen transitions on some datasets.

\begin{table*}[t]
    \centering
    \caption{Ablation of \mymodelbase (N@10). DSQA, SCL, Encoder, CP, and Rerank denote dynamic single-query aggregation, semantic contrastive learning, the context encoder, the decoder's conditional prefix, and semantic reranking, respectively.}

    \label{tab:base_ablation}
    \scriptsize
    \setlength{\tabcolsep}{2pt}
    \renewcommand{\arraystretch}{1.08}
    \begin{tabular*}{\textwidth}{@{\extracolsep{\fill}}l*{18}{r}@{}}
        \toprule
        & \multicolumn{6}{c}{\textbf{Beauty}}
        & \multicolumn{6}{c}{\textbf{Sports}}
        & \multicolumn{6}{c}{\textbf{Toys}} \\
        \cmidrule(lr){2-7}
        \cmidrule(lr){8-13}
        \cmidrule(lr){14-19}
        & \multicolumn{2}{c}{Overall}
        & \multicolumn{2}{c}{Seen}
        & \multicolumn{2}{c}{Unseen}
        & \multicolumn{2}{c}{Overall}
        & \multicolumn{2}{c}{Seen}
        & \multicolumn{2}{c}{Unseen}
        & \multicolumn{2}{c}{Overall}
        & \multicolumn{2}{c}{Seen}
        & \multicolumn{2}{c}{Unseen} \\
        \cmidrule(lr){2-3}
        \cmidrule(lr){4-5}
        \cmidrule(lr){6-7}
        \cmidrule(lr){8-9}
        \cmidrule(lr){10-11}
        \cmidrule(lr){12-13}
        \cmidrule(lr){14-15}
        \cmidrule(lr){16-17}
        \cmidrule(lr){18-19}
        & N@10 & $\Delta(\%)$
        & N@10 & $\Delta(\%)$
        & N@10 & $\Delta(\%)$
        & N@10 & $\Delta(\%)$
        & N@10 & $\Delta(\%)$
        & N@10 & $\Delta(\%)$
        & N@10 & $\Delta(\%)$
        & N@10 & $\Delta(\%)$
        & N@10 & $\Delta(\%)$ \\
        \midrule

        \textbf{\mymodelbase}
        & \multicolumn{2}{c}{\textbf{0.04861}}
        & \multicolumn{2}{c}{\textbf{0.34470}}
        & \multicolumn{2}{c}{\textbf{0.02072}}
        & \multicolumn{2}{c}{\textbf{0.02727}}
        & \multicolumn{2}{c}{\textbf{0.23641}}
        & \multicolumn{2}{c}{\textbf{0.01595}}
        & \multicolumn{2}{c}{\textbf{0.04616}}
        & \multicolumn{2}{c}{\textbf{0.33386}}
        & \multicolumn{2}{c}{\textbf{0.02093}} \\

        w/o DSQA
        & 0.04498 & \decreasedelta{7.47\%}
        & 0.32371 & \decreasedelta{6.09\%}
        & 0.01874 & \decreasedelta{9.56\%}
        & 0.02637 & \decreasedelta{3.30\%}
        & 0.22695 & \decreasedelta{4.00\%}
        & 0.01553 & \decreasedelta{2.63\%}
        & 0.04512 & \decreasedelta{2.25\%}
        & 0.32481 & \decreasedelta{2.71\%}
        & 0.02060 & \decreasedelta{1.58\%} \\

         w/o SCL
        & 0.04499 & \decreasedelta{7.45\%}
        & 0.36253 & \increasedelta{5.17\%}
        & 0.01508 & \decreasedelta{27.22\%}
        & 0.02439 & \decreasedelta{10.56\%}
        & 0.24115 & \increasedelta{2.00\%}
        & 0.01266 & \decreasedelta{20.63\%}
        & 0.04472 & \decreasedelta{3.12\%}
        & 0.37419 & \increasedelta{12.08\%}
        & 0.01583 & \decreasedelta{24.37\%} \\

        w/o Encoder
        & 0.04239 & \decreasedelta{12.80\%}
        & 0.39226 & \increasedelta{13.80\%}
        & 0.00944 & \decreasedelta{54.44\%}
        & 0.02270 & \decreasedelta{16.76\%}
        & 0.27699 & \increasedelta{17.17\%}
        & 0.00895 & \decreasedelta{43.89\%}
        & 0.04433 & \decreasedelta{3.96\%}
        & 0.42350 & \increasedelta{26.85\%}
        & 0.01109 & \decreasedelta{47.01\%} \\

        w/o CP
        & 0.04490 & \decreasedelta{7.63\%}
        & 0.29131 & \decreasedelta{15.49\%}
        & 0.02169 & \increasedelta{4.68\%}
        & 0.02714 & \decreasedelta{0.48\%}
        & 0.19316 & \decreasedelta{18.29\%}
        & 0.01816 & \increasedelta{13.86\%}
        & 0.04360 & \decreasedelta{5.55\%}
        & 0.27145 & \decreasedelta{18.69\%}
        & 0.02362 & \increasedelta{12.85\%} \\
        
        w/o Rerank
        & 0.04779 & \decreasedelta{1.69\%}
        & 0.36965 & \increasedelta{7.24\%}
        & 0.01748 & \decreasedelta{15.64\%}
        & 0.02673 & \decreasedelta{1.98\%}
        & 0.25032 & \increasedelta{5.88\%}
        & 0.01464 & \decreasedelta{8.21\%}
        & 0.04459 & \decreasedelta{3.40\%}
        & 0.33006 & \decreasedelta{1.14\%}
        & 0.01957 & \decreasedelta{6.50\%} \\

        \bottomrule
    \end{tabular*}
\end{table*}

\noindent\textbf{Ablation of \crar.}
Table~\ref{tab:crar_ablation} yields four observations:
(1) Removing either $i_L^{(n)}$ or $\mathcal{B}_n$ degrades performance, with a larger drop for $\mathcal{B}_n$, highlighting the value of generated candidates.
(2) RR substantially degrades performance, and the drops exceed 80\% when all three weighting factors, $\{r_{u,n},c_n,\kappa\}$, are also removed, highlighting the importance of relevance-based retrieval and adaptive weighting.
(3) Removing weighting factors individually or jointly degrades performance, with joint removals generally causing larger drops, demonstrating their individual and combined contributions.
(4) Removing $\bm{q}_n$ causes greater performance drops than removing $\bm{q}_u$. This may be because filtering based on relevance thresholds retains memories aligned with $\bm{q}_u$, while multiple $\bm{q}_n$ provide complementary perspectives for accurate target item prediction.

\begin{table}[ht]
    \centering

    \caption{Ablation of \crar (N@10). RR: random retrieval.}
    \label{tab:crar_ablation}
        \normalsize
    \setlength{\tabcolsep}{0.65mm}
    \renewcommand{\arraystretch}{1.15}

    \def\Inc#1{\textcolor{green!50!black}{#1\%\,\ensuremath{\uparrow}}}
    \def\Dec#1{\textcolor{red!75!black}{#1\%\,\ensuremath{\downarrow}}}

    \resizebox{\columnwidth}{!}{%

    \begin{tabular}{@{}l*{8}{r}@{}}
        \toprule
        & \multicolumn{2}{c}{\textbf{Beauty}}
        & \multicolumn{2}{c}{\textbf{Toys}}
        & \multicolumn{2}{c}{\textbf{Sports}}
        & \multicolumn{2}{c}{\textbf{Home}} \\
        \cmidrule(lr){2-3}
        \cmidrule(lr){4-5}
        \cmidrule(lr){6-7}
        \cmidrule(lr){8-9}

        Model
        & N@10 & $\Delta(\%)$
        & N@10 & $\Delta(\%)$
        & N@10 & $\Delta(\%)$
        & N@10 & $\Delta(\%)$ \\
        \midrule

        w/o $i_L^{(n)}$
        & 0.05523 & \Dec{2.21}
        & 0.05396 & \Dec{4.48}
        & 0.03043 & \Dec{2.72}
        & 0.01960 & \Dec{4.44} \\

        w/o $\mathcal{B}_n$
        & 0.04064 & \Dec{28.05}
        & 0.05311 & \Dec{5.98}
        & 0.02578 & \Dec{17.58}
        & 0.01885 & \Dec{8.09} \\

        \midrule

        RR
        & 0.04390 & \Dec{22.27}
        & 0.03526 & \Dec{37.58}
        & 0.00962 & \Dec{69.25}
        & 0.01292 & \Dec{37.01} \\

        RR + w/o $r_{u,n},c_n,\kappa$
        & 0.00889 & \Dec{84.26}
        & 0.00524 & \Dec{90.72}
        & 0.00602 & \Dec{80.75}
        & 0.00362 & \Dec{82.35} \\

        \midrule

        w/o $r_{u,n}$
        & 0.05580 & \Dec{1.20}
        & 0.05620 & \Dec{0.51}
        & 0.03120 & \Dec{0.26}
        & 0.02038 & \Dec{0.63} \\

        w/o $c_n$
        & 0.05547 & \Dec{1.79}
        & 0.05635 & \Dec{0.25}
        & 0.03127 & \Dec{0.03}
        & 0.02014 & \Dec{1.80} \\

        w/o $\kappa$
        & 0.05630 & \Dec{0.32}
        & 0.05594 & \Dec{0.97}
        & 0.03096 & \Dec{1.02}
        & 0.02009 & \Dec{2.05} \\

        w/o $r_{u,n},c_n$
        & 0.05481 & \Dec{2.96}
        & 0.05617 & \Dec{0.57}
        & 0.03104 & \Dec{0.77}
        & 0.01993 & \Dec{2.83} \\

        w/o $r_{u,n},c_n,\kappa$
        & 0.05481 & \Dec{2.96}
        & 0.05555 & \Dec{1.66}
        & 0.03083 & \Dec{1.44}
        & 0.01975 & \Dec{3.71} \\

        \midrule

        w/o $\bm{q}_u$
        & 0.05398 & \Dec{4.43}
        & 0.05544 & \Dec{1.86}
        & 0.03108 & \Dec{0.64}
        & 0.01999 & \Dec{2.54} \\

        w/o $\bm{q}_n$
        & 0.05270 & \Dec{6.69}
        & 0.05035 & \Dec{10.87}
        & 0.03001 & \Dec{4.06}
        & 0.01947 & \Dec{5.07} \\

        \midrule

        \textbf{\mymodel}
        & \multicolumn{2}{c}{\textbf{0.05648}}
        & \multicolumn{2}{c}{\textbf{0.05649}}
        & \multicolumn{2}{c}{\textbf{0.03128}}
        & \multicolumn{2}{c}{\textbf{0.02051}} \\

        \bottomrule
    \end{tabular}%
    }
\end{table}

\subsection{Additional Experiments}
\subsubsection{Transition Pattern Memorization and Generalization}
We assess TP memorization and generalization based on the previously defined Seen and Unseen transition groups, respectively. As shown in Figure~\ref{fig:seen_unseen_transition_ndcg10}, prediction performance on unseen transitions remains remarkably low across all models, which, together with their overwhelming prevalence (Table~\ref{tab:dataset_statistics}), underscores the importance of further improving TP generalization. Notably, \mymodelbase outperforms SID-based AGR baselines in both groups, demonstrating the benefits of jointly modeling global semantic interest and local collaborative transitions. With \crar, \mymodel further improves performance in both groups, achieving memorization performance comparable to that of IID-based models. These gains may be attributed to \crar's retrieval driven by semantic interests and adaptive integration of relevant collaborative memories, improving both TP memorization and generalization.

\subsubsection{Target Discovery Analysis}
\begin{figure}[ht]
    \centering
    \includegraphics[width=\linewidth]{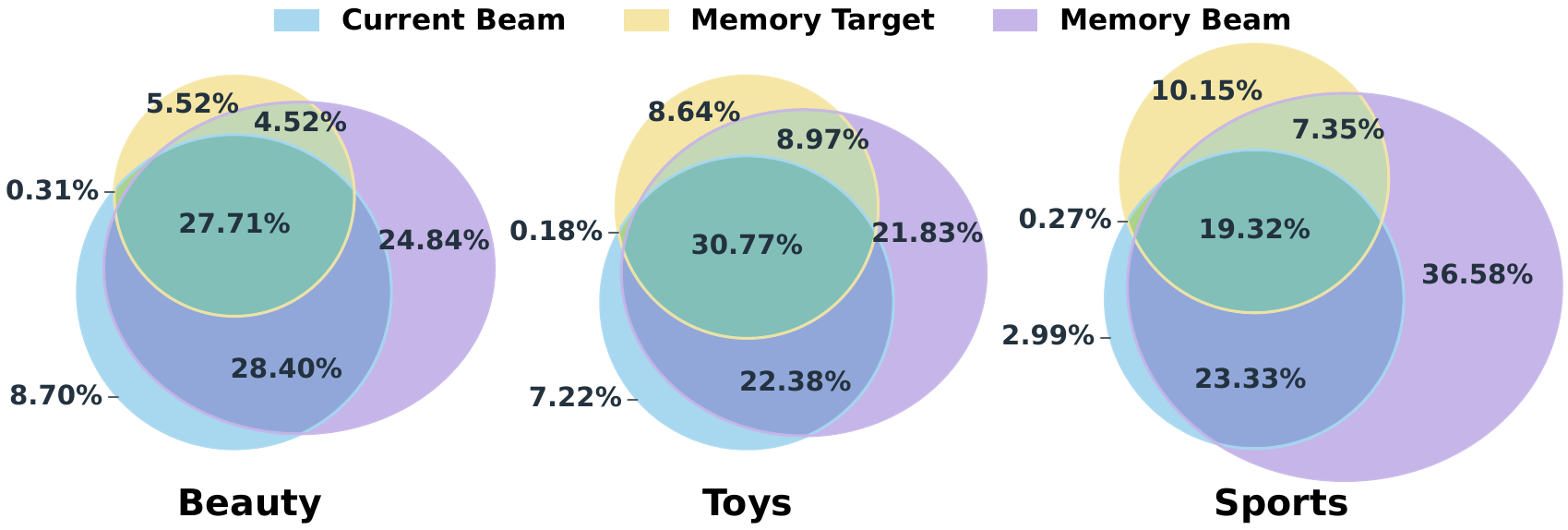}
    \caption{Target item coverage across the three candidate sources (Venn diagram). Percentages are computed over test samples whose target items are covered by at least one candidate source.}
    \label{fig:candidate_sources}
\end{figure}
To assess each source's contribution to target discovery, we measure the proportion of target items covered by $\mathcal{B}_u$, $i_L^{(n)}$, and $\mathcal{B}_n$ ($n\in R_u$).  From Figure~\ref{fig:candidate_sources}, collaborative memories recover many target items missed by $\mathcal{B}_u$, with $\mathcal{B}_n$ contributing more than $i_L^{(n)}$. This highlights the value of leveraging the model's learned collaborative knowledge to discover potential target items beyond the memory target items.

\subsubsection{\crar Case Study}
\begin{figure}[ht]
    \centering
    \includegraphics[width=\linewidth]{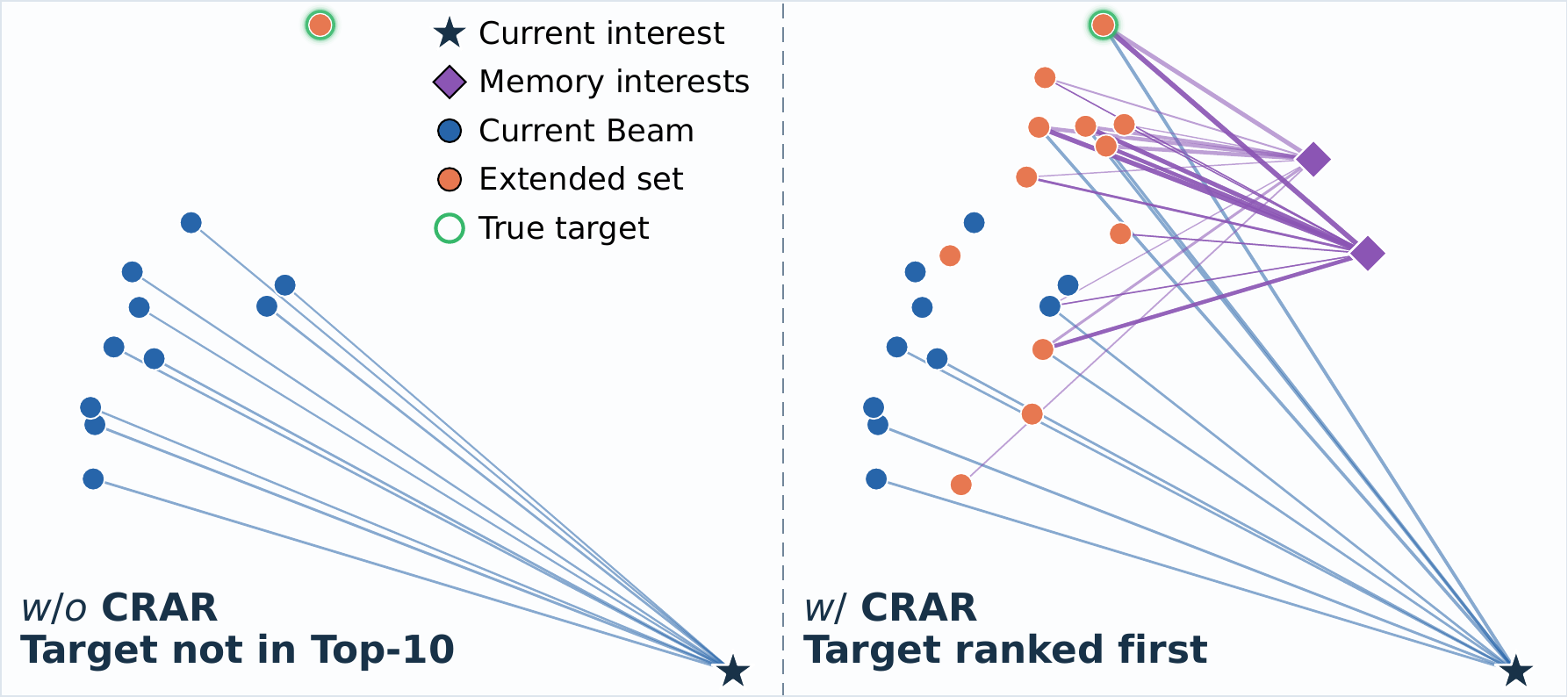}
    \caption{\crar case study on Toys. Lines connect each interest to its 10 most similar candidate items, with widths indicating cosine similarity in the original representation space.}
    \label{fig:interest_case}
\end{figure}
To illustrate how \crar works, we project $\bm{q}$ and $\bm{z}$ from a Toys test case into a shared 2D space using PCA \cite{PCATutorial}. From Figure~\ref{fig:interest_case}, the target item is absent from \mymodelbase's top 10 but is recovered and ranked first by \crar through memory-based candidate expansion and joint evaluation. This case highlights the dual role of collaborative memories in providing high-quality candidates and additional collaborative preferences for candidate assessment.

\subsubsection{Prefix Transition Memorization Analysis}
\begin{figure*}[ht]
    \centering
    \includegraphics[width=\textwidth]{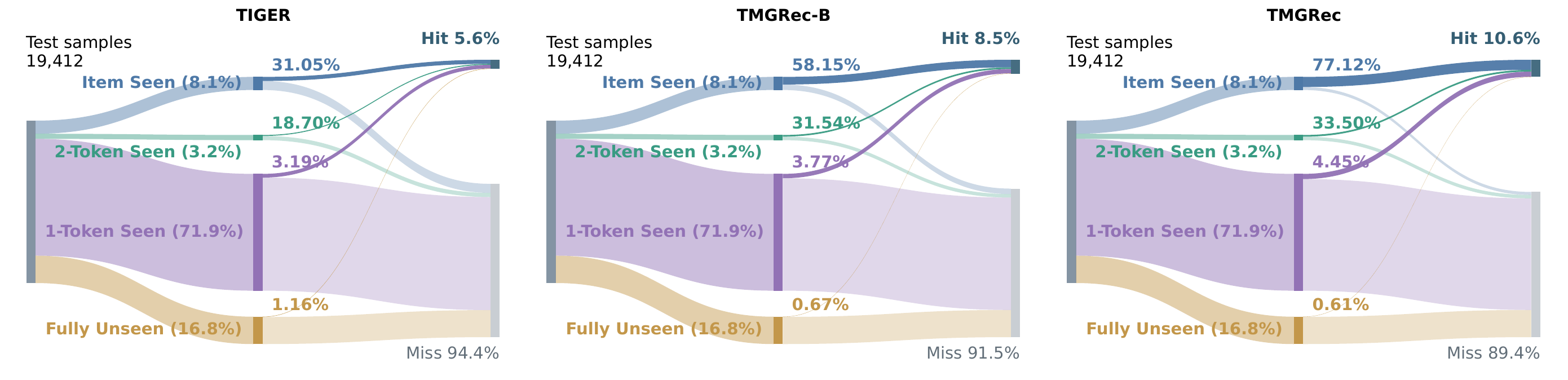}
    \caption{Sample distribution and hit rates across transition granularities.}
    \label{fig:prefix_transition_toys}
\end{figure*}
To assess memorization across transition granularities, we check whether the SID-prefix $n$-gram transitions appear in the Toys training set. Samples are assigned to the first matching group in descending prefix-length order ($3,2,1$): Item Seen, 2-Token Seen, or 1-Token Seen, with unmatched samples assigned to Fully Unseen.

Figure~\ref{fig:prefix_transition_toys} shows the proportions of hits (target items ranked in the top 10) and misses across groups using a Sankey diagram. As transition granularity approaches the item level, prediction performance improves, with increasingly pronounced gains of \mymodelbase and \mymodel over TIGER. Moreover, performance on unseen item transitions is closely tied to prefix $n$-gram transition memorization, highlighting the role of shared tokens in generalization. Despite substantial gains in the first three groups, \mymodel still underperforms TIGER on Fully Unseen transitions, possibly because the semantic associations and collaborative transition signals it relies on provide limited support in this group.

\subsubsection{Encoder Input Analysis}
To investigate how encoder inputs affect user interest modeling, we replace textual soft tokens with learnable IID embeddings (IID Emb.) or concatenated-and-projected SID token embeddings (SID Emb.). From Table~\ref{tab:context_representation}, IID Emb. improves memorization but reduces generalization performance by over 40\%, resulting in lower overall performance. SID Emb. weakens both capabilities, possibly due to weaker item-level discrimination than individual IID embeddings and the loss of fine-grained semantic information.

\begin{table*}[ht]
    \centering
        \caption{Performance with different encoder inputs (N@10).}
 \label{tab:context_representation}
    \normalsize
    \setlength{\tabcolsep}{2pt}
    \renewcommand{\arraystretch}{1.15}

    \resizebox{\textwidth}{!}{%
    \begin{tabular}{@{}l*{18}{r}@{}}
        \toprule
        & \multicolumn{6}{c}{\textbf{Beauty}}

        & \multicolumn{6}{c}{\textbf{Sports}}
        & \multicolumn{6}{c}{\textbf{Toys}} \\
        \cmidrule(lr){2-7}
        \cmidrule(lr){8-13}
        \cmidrule(lr){14-19}

        & \multicolumn{2}{c}{Overall}
        & \multicolumn{2}{c}{Seen}
        & \multicolumn{2}{c}{Unseen}
        & \multicolumn{2}{c}{Overall}
        & \multicolumn{2}{c}{Seen}
        & \multicolumn{2}{c}{Unseen}
        & \multicolumn{2}{c}{Overall}
        & \multicolumn{2}{c}{Seen}
        & \multicolumn{2}{c}{Unseen} \\
        \cmidrule(lr){2-3}
        \cmidrule(lr){4-5}
        \cmidrule(lr){6-7}
        \cmidrule(lr){8-9}
        \cmidrule(lr){10-11}
        \cmidrule(lr){12-13}
        \cmidrule(lr){14-15}
        \cmidrule(lr){16-17}
        \cmidrule(lr){18-19}

        Model
        & N@10 & $\Delta(\%)$
        & N@10 & $\Delta(\%)$
        & N@10 & $\Delta(\%)$
        & N@10 & $\Delta(\%)$
        & N@10 & $\Delta(\%)$
        & N@10 & $\Delta(\%)$
        & N@10 & $\Delta(\%)$
        & N@10 & $\Delta(\%)$
        & N@10 & $\Delta(\%)$ \\
        \midrule

        \textbf{\mymodelbase}
        & \multicolumn{2}{c}{\textbf{0.04861}}
        & \multicolumn{2}{c}{0.34470}
        & \multicolumn{2}{c}{\textbf{0.02072}}
        & \multicolumn{2}{c}{\textbf{0.02727}}
        & \multicolumn{2}{c}{0.23641}
        & \multicolumn{2}{c}{\textbf{0.01595}}
        & \multicolumn{2}{c}{\textbf{0.04616}}
        & \multicolumn{2}{c}{0.33386}
        & \multicolumn{2}{c}{\textbf{0.02093}} \\

        IID Emb.
        & 0.04486 & \decreasedelta{\phantom{0}7.71\%}
        & \textbf{0.39525} & \increasedelta{14.66\%}
        & 0.01185 & \decreasedelta{42.81\%}
        & 0.02300 & \decreasedelta{15.66\%}
        & \textbf{0.27395} & \increasedelta{15.88\%}
        & 0.00943 & \decreasedelta{40.88\%}
        & 0.04275 & \decreasedelta{\phantom{0}7.39\%}
        & \textbf{0.39120} & \increasedelta{17.17\%}
        & 0.01219 & \decreasedelta{41.76\%} \\

        SID Emb.
        & 0.04589 & \decreasedelta{\phantom{0}5.60\%}
        & 0.33597 & \decreasedelta{\phantom{0}2.53\%}
        & 0.01858 & \decreasedelta{10.33\%}
        & 0.02442 & \decreasedelta{10.45\%}
        & 0.21595 & \decreasedelta{\phantom{0}8.65\%}
        & 0.01406 & \decreasedelta{11.85\%}
        & 0.04328 & \decreasedelta{\phantom{0}6.24\%}
        & 0.32394 & \decreasedelta{\phantom{0}2.97\%}
                & 0.01867 & \decreasedelta{10.80\%} \\

        \bottomrule
    \end{tabular}%
    }
\end{table*}

\subsubsection{Conditional Prefix Length Analysis}
\begin{figure}[ht]
    \centering
    \includegraphics[width=\linewidth]{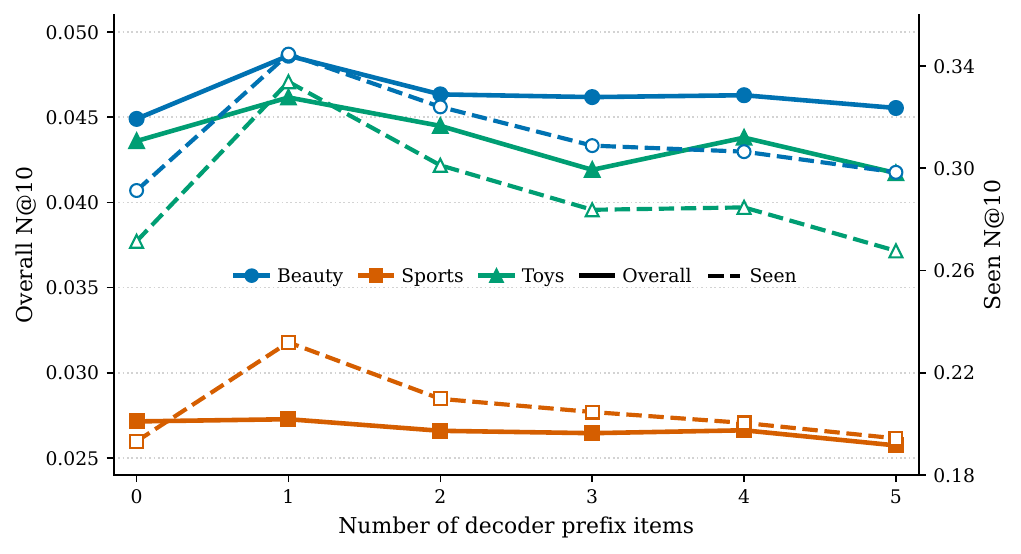}
   \caption{Effect of conditional prefix length $\ell_u$ on N@10.}
    \label{fig:decoder_prefix_num_items}
\end{figure}

To assess the impact of $\ell_u$, we vary it from 0 to 5. From Figure~\ref{fig:decoder_prefix_num_items}, both Overall and Seen N@10 peak at $\ell_u=1$, indicating the importance of modeling local collaborative transitions for TP memorization. Further increasing $\ell_u$ generally degrades performance, possibly because excessive historical information interferes with modeling key TPs.

\subsubsection{Plug-and-Play Capability}
\begin{figure}[ht]
    \centering
    \includegraphics[width=\columnwidth]{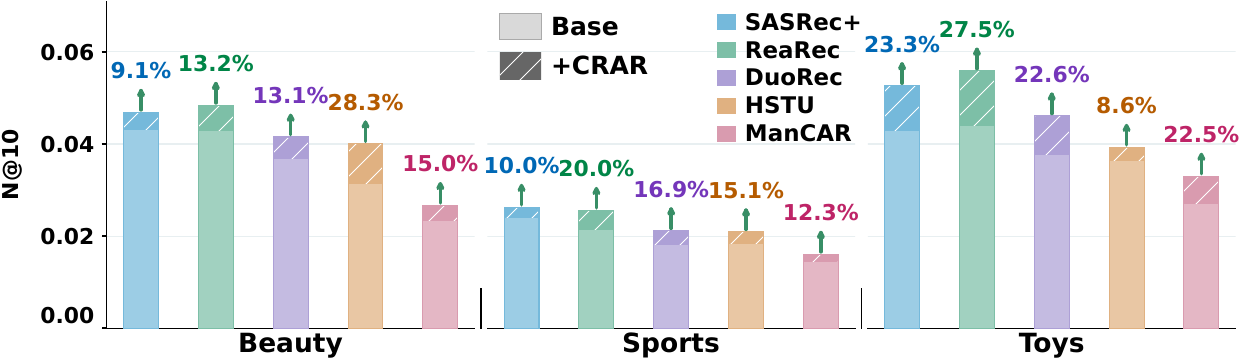}
    \caption{Plug-and-play capability of \crar.}
    \label{fig:plug_and_play_ndcg10}
\end{figure}

To assess \crar's general applicability, we apply it to five IID-based models. From Figure~\ref{fig:plug_and_play_ndcg10}, \crar consistently improves all five models via collaborative memories that provide promising candidates and additional collaborative preferences, demonstrating its plug-and-play capability.

\section{Related Work}
\subsection{Generative Recommendation}

TIGER \cite{TIGER} pioneers SID-based AGR through RQ-VAE tokenization and autoregressive generation. Subsequently, LETTER \cite{LETTER} incorporates collaborative signals and diversity constraints into its tokenizer; RPG \cite{RPG} proposes a long-SID-based parallel architecture to improve semantic utilization and inference efficiency; and OMG \cite{OMG} combines collaborative modeling and semantic generation to mitigate semantic preference bias. Diffusion-based generation \cite{DiffGRM,LLaDA-Rec,MDGR}, reasoning enhancement \cite{OneRec-Think,REG4Rec,SIDReasoner}, and reinforcement learning \cite{MiniOneRec,GenRec,HCGRec} have also emerged as key research directions in generative recommendation. However, TP memorization has received little attention. Although IIRG \cite{IIRG} explores a related issue, it primarily focuses on improving generalization. In contrast, our work focuses on both TP memorization and generalization in SID-based AGR.

\subsection{Retrieval-Augmented Recommendation}
RAG \cite{RAG} enhances generation through external knowledge retrieval, inspiring retrieval augmentation in recommender systems to address data sparsity \cite{ReDA,REDS}, long-tail issues \cite{MASR,RaSeRec}, popularity bias \cite{REDS}, and distribution shifts \cite{RaSeRec,ReAd}. However, these methods target IID-based models, often involve multi-stage training or learnable auxiliary modules, and lack dedicated mechanisms for TP memorization and generalization in SID-based AGR. To this end, we propose \crar, which retrieves collaborative memories locally and globally to enhance TP memorization and generalization, respectively, and leverages these memories to expand the candidate set and adaptively refine predictions without additional training.

\section{Conclusion}
In this work, we propose \mymodel to unify the modeling of TP memorization and generalization in SID-based AGR. In \mymodelbase, we employ dynamic single-query aggregation to create an information bottleneck between the encoder and decoder, and use semantic contrastive learning to extract a compact global semantic interest for TP generalization. Guided by this interest, the decoder focuses on modeling local collaborative transitions through causal attention conditioned on recent item SIDs for TP memorization. Furthermore, \crar transforms training samples and learned collaborative knowledge into a retrievable collaborative memory bank. It retrieves memories locally and globally, expands the candidate set, and adaptively integrates collaborative preferences to refine predictions without additional training. Extensive experiments demonstrate the advantages of \mymodel in TP memorization, generalization, and overall performance, as well as the plug-and-play capability of \crar.

\bibliographystyle{ACM-Reference-Format}
\bibliography{refs}

@inproceedings{TIGER,
  title = {Recommender Systems with Generative Retrieval},
  author = {Rajput, Shashank and others},
  booktitle = {NeurIPS},
  year = {2023}
}

@inproceedings{LC-Rec,
  title = {Adapting Large Language Models by Integrating Collaborative Semantics for Recommendation},
  author = {Zheng, Bowen and others},
  booktitle = {ICDE},
  year = {2024}
}

@inproceedings{LETTER,
  title = {Learnable Item Tokenization for Generative Recommendation},
  author = {Wang, Wenjie and others},
  booktitle = {CIKM},
  year = {2024}
}

@inproceedings{SASRec,
  title = {Self-Attentive Sequential Recommendation},
  author = {Kang, Wang-Cheng and others},
  booktitle = {ICDM},
  year = {2018}
}

@inproceedings{DuoRec,
  title = {Contrastive Learning for Representation Degeneration Problem in Sequential Recommendation},
  author = {Qiu, Ruihong and others},
  booktitle = {WSDM},
  year = {2022}
}

@inproceedings{QARM,
  title = {{QARM}: Quantitative Alignment Multi-Modal Recommendation at Kuaishou},
  author = {Luo, Xinchen and others},
  booktitle = {CIKM},
  year = {2025}
}

@article{ReaRec,
  title = {Think Before Recommend: Unleashing the Latent Reasoning Power for Sequential Recommendation},
  author = {Tang, Jiakai and others},
  journal = {IEEE Trans. Knowl. Data Eng.},
  year = {2026}
}

@inproceedings{ManCAR,
  title = {{ManCAR}: Manifold-Constrained Latent Reasoning with Adaptive Test-Time Computation for Sequential Recommendation},
  author = {Yang, Kun and others},
  booktitle = {KDD},
  year = {2026}
}

@inproceedings{HSTU,
  title = {Actions Speak Louder than Words: Trillion-Parameter Sequential Transducers for Generative Recommendations},
  author = {Zhai, Jiaqi and others},
  booktitle = {ICML},
  year = {2024}
}

@inproceedings{ETEGRec,
  title = {Generative Recommender with End-to-End Learnable Item Tokenization},
  author = {Liu, Enze and others},
  booktitle = {SIGIR},
  year = {2025}
}

@inproceedings{EAGER,
  title = {{EAGER}: Two-Stream Generative Recommender with Behavior-Semantic Collaboration},
  author = {Wang, Ye and others},
  booktitle = {KDD},
  year = {2024}
}

@article{LIGER,
  title = {Unifying Generative and Dense Retrieval for Sequential Recommendation},
  author = {Yang, Liu and others},
  journal = {TMLR},
  year = {2025}
}

@inproceedings{DiffGRM,
  title = {{DiffGRM}: Diffusion-based Generative Recommendation Model},
  author = {Liu, Zhao and others},
  booktitle = {WWW},
  year = {2026}
}

@inproceedings{LLaDA-Rec,
  title = {{LLaDA-Rec}: Discrete Diffusion for Parallel Semantic {ID} Generation in Generative Recommendation},
  author = {Shi, Teng and others},
  booktitle = {EMNLP},
  year = {2026}
}

@article{MiniOneRec,
  title = {{MiniOneRec}: An Open-Source Framework for Scaling Generative Recommendation},
  author = {Kong, Xiaoyu and others},
  journal = {arXiv:2510.24431},
  year = {2025}
}

@article{OneRec,
  title = {{OneRec}: Unifying Retrieve and Rank with Generative Recommender and Iterative Preference Alignment},
  author = {Deng, Jiaxin and others},
  journal = {arXiv:2502.18965},
  year = {2025}
}

@inproceedings{OneRec-Think,
  title = {{OneRec-Think}: In-Text Reasoning for Generative Recommendation},
  author = {Liu, Zhanyu and others},
  booktitle = {ACL},
  year = {2026}
}

@inproceedings{REG4Rec,
  title = {{REG4Rec}: Reasoning-Enhanced Generative Model for Large-Scale Recommendation Systems},
  author = {Xing, Haibo and others},
  booktitle = {ICDE},
  year = {2026}
}

@inproceedings{MQL4GRec,
  title = {Multimodal Quantitative Language for Generative Recommendation},
  author = {Zhai, Jianyang and others},
  booktitle = {ICLR},
  year = {2025}
}

@inproceedings{MACRec,
  title = {Multi-Aspect Cross-modal Quantization for Generative Recommendation},
  author = {Zhang, Fuwei and others},
  booktitle = {AAAI},
  year = {2026}
}

@inproceedings{RPG,
  title = {Generating Long Semantic {IDs} in Parallel for Recommendation},
  author = {Hou, Yupeng and others},
  booktitle = {KDD},
  year = {2025}
}

@inproceedings{Sentence-T5,
  title = {{Sentence-T5}: Scalable Sentence Encoders from Pre-trained Text-to-Text Models},
  author = {Ni, Jianmo and others},
  booktitle = {Findings of ACL},
  year = {2022}
}

@inproceedings{CLIP,
  title = {Learning Transferable Visual Models From Natural Language Supervision},
  author = {Radford, Alec and others},
  booktitle = {ICML},
  year = {2021}
}

@article{OneRec-V1,
  title = {{OneRec} Technical Report},
  author = {Zhou, Guorui and others},
  journal = {arXiv:2506.13695},
  year = {2025}
}

@inproceedings{UpsandDowns,
  title = {Ups and Downs: Modeling the Visual Evolution of Fashion Trends with One-Class Collaborative Filtering},
  author = {He, Ruining and others},
  booktitle = {WWW},
  year = {2016}
}

@inproceedings{BERT4Rec,
  title = {{BERT4Rec}: Sequential Recommendation with Bidirectional Encoder Representations from Transformer},
  author = {Sun, Fei and others},
  booktitle = {CIKM},
  year = {2019}
}

@inproceedings{S3-Rec,
  title = {{S3-Rec}: Self-Supervised Learning for Sequential Recommendation with Mutual Information Maximization},
  author = {Zhou, Kun and others},
  booktitle = {CIKM},
  year = {2020}
}

@inproceedings{VQ-Rec,
  title = {Learning Vector-Quantized Item Representation for Transferable Sequential Recommenders},
  author = {Hou, Yupeng and others},
  booktitle = {WWW},
  year = {2023}
}

@inproceedings{MMSR,
  title = {Adaptive Multi-Modalities Fusion in Sequential Recommendation Systems},
  author = {Hu, Hengchang and others},
  booktitle = {CIKM},
  year = {2023}
}

@inproceedings{CARD,
  title = {{CARD}: Non-Uniform Quantization of Visual Semantic Unit for Generative Recommendation},
  author = {Wei, Yibiao and others},
  booktitle = {SIGIR},
  year = {2026}
}

@inproceedings{MASR,
  title = {Memory Bank Augmented Long-tail Sequential Recommendation},
  author = {Hu, Yidan and others},
  booktitle = {CIKM},
  year = {2022}
}

@inproceedings{AdaRetrieval,
  title = {{Ada-Retrieval}: An Adaptive Multi-Round Retrieval Paradigm for Sequential Recommendations},
  author = {Li, Lei and others},
  booktitle = {AAAI},
  year = {2024}
}

@article{RaSeRec,
  title = {{RaSeRec}: Retrieval-Augmented Sequential Recommendation},
  author = {Zhao, Xinping and others},
  journal = {arXiv:2412.18378},
  year = {2024}
}

@inproceedings{ReAd,
  title = {Retrieve-then-Adapt: Test-Time Retrieval-Augmentation for Sequential Recommendation},
  author = {Tang, Xing and others},
  booktitle = {CIKM},
  year = {2026}
}

@article{REDS,
  title = {Learning Popularity-Aware User Representations for Sequential Recommendation via Retrieval-Augmentation},
  author = {Han, Jiyoung and others},
  journal = {ACM Trans. Inf. Syst.},
  year = {2026}
}

@inproceedings{OMG,
  title = {Unifying Behavior Modeling and Semantic Generation for Generative Recommendation},
  author = {Wu, Binquan and others},
  booktitle = {KDD},
  year = {2026}
}

@inproceedings{ED2,
  title = {Unleash {LLMs} Potential for Sequential Recommendation by Coordinating Dual Dynamic Index Mechanism},
  author = {Yin, Jun and others},
  booktitle = {WWW},
  year = {2025}
}

@inproceedings{GenSAR,
  title = {{GenSAR}: Unifying Balanced Search and Recommendation with Generative Retrieval},
  author = {Shi, Teng and others},
  booktitle = {RecSys},
  year = {2025}
}

@inproceedings{MQSATED,
  title = {Collaboration and Transition: Distilling Item Transitions into Multi-Query Self-Attention for Sequential Recommendation},
  author = {Zhu, Tianyu and others},
  booktitle = {WSDM},
  year = {2024}
}

@inproceedings{RAG,
  title = {Retrieval-Augmented Generation for Knowledge-Intensive {NLP} Tasks},
  author = {Lewis, Patrick and others},
  booktitle = {NeurIPS},
  year = {2020}
}

@inproceedings{ReDA,
  title = {A Relevant and Diverse Retrieval-enhanced Data Augmentation Framework for Sequential Recommendation},
  author = {Bian, Shuqing and others},
  booktitle = {CIKM},
  year = {2022}
}

@inproceedings{ItemRAG,
  title = {{ItemRAG}: Item-Based Retrieval-Augmented Generation for {LLM}-Based Recommendation},
  author = {Kim, Sunwoo and others},
  booktitle = {SIGIR},
  year = {2026}
}

@inproceedings{MemGenGR,
  title = {On the Memorization and Generalization of Generative Recommendation},
  author = {Ding, Yijie and others},
  booktitle = {KDD},
  year = {2026}
}

@article{IIRG,
  title = {On the Memorization Behavior of {LLMs} in Generative Recommendation: Observations, Implications, and Training Strategies},
  author = {Kim, Sunwoo and others},
  journal = {arXiv:2606.17276},
  year = {2026}
}

@article{TrieRec,
  title = {Trie-Aware Transformers for Generative Recommendation},
  author = {Xu, Zhenxiang and others},
  journal = {arXiv:2602.21677},
  year = {2026}
}

@inproceedings{BillionScale,
  title = {Billion-scale Commodity Embedding for E-commerce Recommendation in Alibaba},
  author = {Wang, Jizhe and others},
  booktitle = {KDD},
  year = {2018}
}

@inproceedings{IU4Rec,
  title = {{IU4Rec}: Interest Unit-Based Product Organization and Recommendation for E-Commerce Platform},
  author = {Wu, Wenhao and others},
  booktitle = {KDD},
  year = {2025}
}

@inproceedings{NEON,
  title = {{NEON}: Living Needs Prediction System in Meituan},
  author = {Lan, Xiaochong and others},
  booktitle = {KDD},
  year = {2023}
}

@inproceedings{OneLoc,
  title = {{OneLoc}: Geo-Aware Generative Recommender Systems for Local Life Service},
  author = {Wei, Zhipeng and others},
  booktitle = {WSDM},
  year = {2026}
}

@inproceedings{NxtPost,
  title = {{NxtPost}: User To Post Recommendations In Facebook Groups},
  author = {Rangadurai, Kaushik and others},
  booktitle = {KDD},
  year = {2022}
}

@inproceedings{AffectiveSignals,
  title = {Affective Signals in a Social Media Recommender System},
  author = {Dwivedi-Yu, Jane and others},
  booktitle = {KDD},
  year = {2022}
}

@inproceedings{SAQRec,
  title = {{SAQRec}: Aligning Recommender Systems to User Satisfaction via Questionnaire Feedback},
  author = {Zhang, Kepu and others},
  booktitle = {CIKM},
  year = {2024}
}

@inproceedings{SurrogateUX,
  title = {Surrogate for Long-Term User Experience in Recommender Systems},
  author = {Wang, Yuyan and others},
  booktitle = {KDD},
  year = {2022}
}

@inproceedings{UserFatigue,
  title = {Quantifying and Leveraging User Fatigue for Interventions in Recommender Systems},
  author = {Sagtani, Hitesh and others},
  booktitle = {SIGIR},
  year = {2023}
}

@inproceedings{STAN,
  title = {{STAN}: Stage-Adaptive Network for Multi-Task Recommendation by Learning User Lifecycle-Based Representation},
  author = {Li, Wanda and others},
  booktitle = {RecSys},
  year = {2023}
}

@inproceedings{BetterGenSID,
  title = {Better Generalization with Semantic IDs: A Case Study in Ranking for Recommendations},
  author = {Singh, Anima and others},
  booktitle = {RecSys},
  year = {2024}
}

@inproceedings{LightRec,
  title = {{LightRec}: A Memory and Search-Efficient Recommender System},
  author = {Lian, Defu and others},
  booktitle = {WWW},
  year = {2020}
}

@inproceedings{MCLSR,
  title = {Multi-level Contrastive Learning Framework for Sequential Recommendation},
  author = {Wang, Ziyang and others},
  booktitle = {CIKM},
  year = {2022}
}

@inproceedings{CLA-Rec,
  title = {Contrastive Learning for Adapting Language Model to Sequential Recommendation},
  author = {Liang, Fei-Yao and others},
  booktitle = {ICDM},
  year = {2024}
}

@inproceedings{D2K,
  title = {{D2K}: Turning Historical Data into Retrievable Knowledge for Recommender Systems},
  author = {Qin, Jiarui and others},
  booktitle = {WWW},
  year = {2025}
}

@inproceedings{ETUDE,
  title = {{ETUDE}: Evaluating the Inference Latency of Session-Based Recommendation Models at Scale},
  author = {Kersbergen, Barrie and others},
  booktitle = {ICDE},
  year = {2024}
}

@inproceedings{Serenade,
  title = {Serenade: Low-Latency Session-Based Recommendation in e-Commerce at Scale},
  author = {Kersbergen, Barrie and others},
  booktitle = {SIGMOD},
  year = {2022}
}

@inproceedings{RecDenoiser,
  title = {Denoising Self-Attentive Sequential Recommendation},
  author = {Chen, Huiyuan and others},
  booktitle = {RecSys},
  year = {2022}
}

@inproceedings{PMAN,
  title = {Probabilistic Masked Attention Networks for Explainable Sequential Recommendation},
  author = {Chen, Huiyuan and others},
  booktitle = {IJCAI},
  year = {2023}
}

@inproceedings{FAISSRec,
  title = {A Multi-Objective Benchmark of FAISS Indexes for Lightweight On-Device Recommendation Retrieval},
  author = {Hamidi, Charaf and others},
  booktitle = {ISIVC},
  year = {2026}
}

@inproceedings{CAUSE,
  title = {Accelerating Generative Recommendation via Simple Categorical User Sequence Compression},
  author = {Liu, Qijiong and others},
  booktitle = {WSDM},
  year = {2026}
}

@inproceedings{MIMN,
  title = {Practice on Long Sequential User Behavior Modeling for Click-Through Rate Prediction},
  author = {Pi, Qi and others},
  booktitle = {KDD},
  year = {2019}
}

@article{Faiss,
  title = {The Faiss Library},
  author = {Douze, Matthijs and others},
  journal = {IEEE Trans. Big Data},
  year = {2026}
}

@article{PCATutorial,
  title = {Tutorial on PCA and approximate PCA and approximate kernel PCA},
  author = {Marukatat, Sanparith},
  journal = {Artif. Intell. Rev.},
  year = {2023}
}

@inproceedings{DPR,
  title = {Dense Passage Retrieval for Open-Domain Question Answering},
  author = {Karpukhin, Vladimir and others},
  booktitle = {EMNLP},
  year = {2020}
}

@inproceedings{RETRO,
  title = {Improving Language Models by Retrieving from Trillions of Tokens},
  author = {Borgeaud, Sebastian and others},
  booktitle = {ICML},
  year = {2022}
}

@inproceedings{BLIP-2,
  title = {{BLIP-2}: Bootstrapping Language-Image Pre-training with Frozen Image Encoders and Large Language Models},
  author = {Li, Junnan and others},
  booktitle = {ICML},
  year = {2023}
}

@inproceedings{MDGR,
  title = {{MDGR}: Masked Diffusion Generative Recommendation},
  author = {Mu, Lingyu and others},
  booktitle = {RecSys},
  year = {2026}
}

@inproceedings{SIDReasoner,
  title = {Reasoning over Semantic {IDs} Enhances Generative Recommendation},
  author = {He, Yingzhi and others},
  booktitle = {KDD},
  year = {2026}
}

@inproceedings{GenRec,
  title = {{GenRec}: A Preference-Oriented Generative Framework for Large-Scale Recommendation},
  author = {Zou, Yanyan and others},
  booktitle = {SIGIR},
  year = {2026}
}

@inproceedings{HCGRec,
  title = {Learning from Unreachable Rewards: Hint-Conditioned Reinforcement Learning for Generative Recommendation},
  author = {Zhang, Kangning and others},
  booktitle = {CIKM},
  year = {2026}
}

@article{MovieLens,
  title = {The {MovieLens} Datasets: History and Context},
  author = {Harper, F. Maxwell and others},
  journal = {ACM Trans. Interact. Intell. Syst.},
  year = {2015}
}

\appendix
\begin{center}
    {\Large \textbf{Appendices}}
\end{center}

\section{Dataset Statistics}

Table~\ref{tab:dataset_statistics} summarizes the statistics of the four preprocessed datasets, including the proportion of test samples whose transition patterns appear in the training set.

\begin{table}[ht]
    \centering
    \caption{Dataset statistics. Inter. denotes the number of interactions, Avg. Len. denotes the average interaction sequence length, and Seen Ratio denotes the proportion of test samples whose directed transitions appear in the training set.}
    \label{tab:dataset_statistics}
    \normalsize
    \setlength{\tabcolsep}{1.5pt}
    \renewcommand{\arraystretch}{1.1}
    \begin{tabular*}{\columnwidth}{@{\extracolsep{\fill}}lccccc@{}}
        \toprule
        \textbf{Dataset}
        & \textbf{Users}
        & \textbf{Items}
        & \textbf{Inter.}
        & \textbf{Avg. Len.}
        & \textbf{Seen Ratio} \\
        \midrule
        Beauty & 22,363 & 12,101 & 198,502 & 8.88 & 8.61\% \\
        Sports & 35,598 & 18,357 & 296,337 & 8.32 & 5.13\% \\
        Toys   & 19,412 & 11,924 & 167,597 & 8.63 & 8.06\% \\
        Home   & 66,519 & 28,237 & 551,682 & 8.29 & 3.59\% \\
        \bottomrule
    \end{tabular*}
\end{table}

\section{Recommendation Performance across User Activity Levels}
To evaluate recommendation performance across different levels of user activity, we group test users by interaction history length (0--5, 6--10, 11--15, and 16+). From Table~\ref{tab:sequence_length}, \mymodel achieves the best performance in all 16 groups across the four datasets, demonstrating its robustness across different user activity levels. Moreover, the consistent gains over \mymodelbase highlight the effectiveness of \crar across all groups.
\begin{table*}[ht]
    \centering
     \caption{Performance across user activity levels (N@10). The last two rows report relative gains over the best baseline and \mymodelbase, respectively.}
    \label{tab:sequence_length}
    \normalsize
    \setlength{\tabcolsep}{0.2pt}
    \renewcommand{\arraystretch}{1.15}

    \resizebox{\textwidth}{!}{%
    \begin{tabular}{@{}l@{\hspace{5pt}}*{16}{c}@{}}
        \toprule
        \textbf{Model}
        & \multicolumn{4}{c}{\textbf{Beauty}}
        & \multicolumn{4}{c}{\textbf{Sports}}
        & \multicolumn{4}{c}{\textbf{Toys}}
        & \multicolumn{4}{c}{\textbf{Home}} \\
        \cmidrule(lr){2-5}
        \cmidrule(lr){6-9}
        \cmidrule(lr){10-13}
        \cmidrule(lr){14-17}

        & 0--5 & 6--10 & 11--15 & 16+
        & 0--5 & 6--10 & 11--15 & 16+
        & 0--5 & 6--10 & 11--15 & 16+
        & 0--5 & 6--10 & 11--15 & 16+ \\
        \midrule

        SASRec+
        & 0.0382 & 0.0416 & 0.0476 & 0.0762
        & 0.0246 & 0.0247 & 0.0181 & 0.0211
        & 0.0451 & 0.0383 & 0.0356 & \underline{0.0520}
        & 0.0144 & 0.0142 & 0.0154 & 0.0219 \\

        HSTU
        & 0.0278 & 0.0294 & 0.0373 & 0.0550
        & 0.0181 & 0.0184 & 0.0185 & 0.0181
        & 0.0384 & 0.0329 & 0.0302 & 0.0416
        & 0.0120 & 0.0128 & 0.0117 & 0.0183 \\

        DuoRec
        & 0.0314 & 0.0336 & 0.0384 & 0.0661
        & 0.0215 & 0.0189 & 0.0178 & 0.0202
        & 0.0408 & 0.0345 & 0.0352 & 0.0430
        & 0.0133 & 0.0125 & 0.0125 & 0.0172 \\

        TIGER
        & 0.0323 & 0.0300 & 0.0330 & 0.0493
        & 0.0221 & 0.0163 & 0.0163 & 0.0128
        & 0.0348 & 0.0236 & 0.0152 & 0.0205
        & 0.0123 & 0.0103 & 0.0108 & 0.0126 \\

        OMG
        & 0.0344 & 0.0362 & 0.0466 & 0.0754
        & 0.0224 & 0.0195 & 0.0195 & 0.0189
        & 0.0398 & 0.0293 & 0.0288 & 0.0285
        & 0.0125 & 0.0113 & 0.0121 & 0.0188 \\

        RPG
        & 0.0391 & 0.0440 & 0.0471 & 0.0823
        & 0.0258 & 0.0228 & 0.0219 & \underline{0.0217}
        & \underline{0.0513} & \underline{0.0391} & 0.0364 & 0.0474
        & 0.0158 & 0.0150 & 0.0161 & \underline{0.0251} \\

        \midrule

        \textbf{\mymodelbase}
        & \underline{0.0429} & \underline{0.0475} & \underline{0.0557} & \underline{0.0834}
        & \underline{0.0299} & \underline{0.0260} & \underline{0.0230} & 0.0182
        & \underline{0.0513} & 0.0387 & \underline{0.0413} & 0.0459
        & \underline{0.0176} & \underline{0.0171} & \underline{0.0171} & 0.0231 \\

        \textbf{\mymodel}
        & \textbf{0.0502} & \textbf{0.0548} & \textbf{0.0667} & \textbf{0.0945}
        & \textbf{0.0335} & \textbf{0.0296} & \textbf{0.0307} & \textbf{0.0228}
        & \textbf{0.0607} & \textbf{0.0496} & \textbf{0.0519} & \textbf{0.0605}
        & \textbf{0.0206} & \textbf{0.0194} & \textbf{0.0208} & \textbf{0.0256} \\

        \midrule

        \textbf{Imp. vs. Best Baseline}
        & \increasedelta{28.39\%} & \increasedelta{24.55\%} & \increasedelta{40.13\%} & \increasedelta{14.82\%}
        & \increasedelta{29.84\%} & \increasedelta{19.84\%} & \increasedelta{40.18\%} & \increasedelta{5.07\%}
        & \increasedelta{18.32\%} & \increasedelta{26.85\%} & \increasedelta{42.58\%} & \increasedelta{16.35\%}
        & \increasedelta{30.38\%} & \increasedelta{29.33\%} & \increasedelta{29.19\%} & \increasedelta{1.99\%} \\

        \textbf{Imp. vs. Base Model}
        & \increasedelta{17.02\%} & \increasedelta{15.37\%} & \increasedelta{19.75\%} & \increasedelta{13.31\%}
        & \increasedelta{12.04\%} & \increasedelta{13.85\%} & \increasedelta{33.48\%} & \increasedelta{25.27\%}
        & \increasedelta{18.32\%} & \increasedelta{28.17\%} & \increasedelta{25.67\%} & \increasedelta{31.81\%}
        & \increasedelta{17.05\%} & \increasedelta{13.45\%} & \increasedelta{21.64\%} & \increasedelta{10.82\%} \\

        \bottomrule
    \end{tabular}%
    }
\end{table*}

\section{Recommendation Performance across Item Frequency Groups}
\begin{figure}[htp]
        \centering
        \includegraphics[width=1\linewidth]{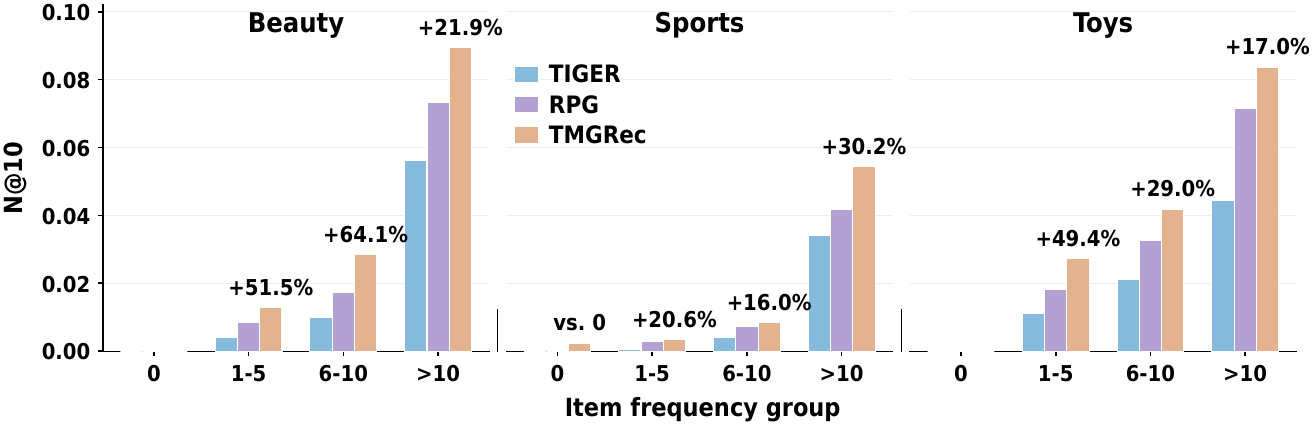}
     \caption{Recommendation performance across item frequency groups (N@10). The percentages indicate the relative improvements of \mymodel over the best baseline in each group.}
    \label{fig:item_frequency}
\end{figure}

To evaluate recommendation performance across different item frequencies, we divide test samples into four groups (0, 1--5, 6--10, and $>10$) based on target item frequency in the training set. From Figure~\ref{fig:item_frequency}, \mymodel outperforms both baselines across all nonzero-frequency groups, demonstrating its effectiveness in long-tail recommendation while maintaining its advantage on high-frequency items. Moreover, \mymodel is the only model to achieve nonzero performance on cold-start items in Sports.

\section{Hyperparameter Sensitivity Analysis}
\label{app:hyperparameter}
We further investigate the effects of the contrastive temperature $\tau_{\mathrm{cl}}$, retrieval threshold $\delta$, and numbers of locally and globally retrieved memories ($K_{\mathrm{local}}$ and $K_{\mathrm{global}}$) on recommendation performance.

\begin{figure}[htp]
    \centering
    \includegraphics[width=\columnwidth]{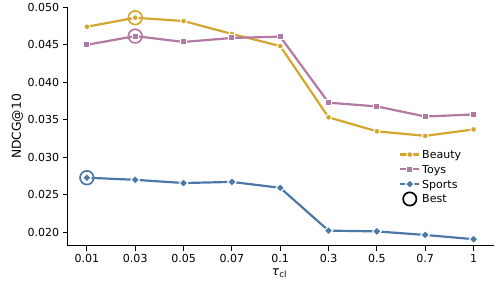}
  \caption{Effect of the contrastive temperature $\tau_{\mathrm{cl}}$ on \mymodelbase (N@10).}
    \label{fig:temperature_ndcg10}
\end{figure}

\noindent\textbf{Contrastive Temperature $\tau_{\mathrm{cl}}$.}
As shown in Figure~\ref{fig:temperature_ndcg10}, \mymodelbase performs better at smaller values of $\tau_{\mathrm{cl}}$, while recommendation performance generally declines as $\tau_{\mathrm{cl}}$ increases. This may be because a higher temperature reduces the sensitivity of contrastive learning to differences in positive and negative similarity scores, weakening the discriminative ability of user interest representations.

\begin{figure}[htp]
    \centering
    \includegraphics[width=1\linewidth]{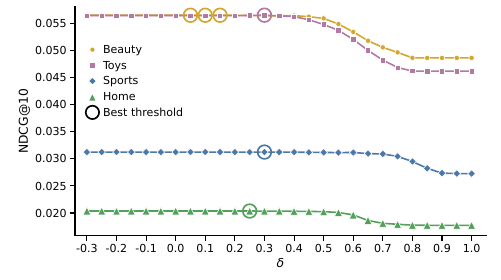}
    \caption{Effect of the retrieval threshold $\delta$ on \mymodel (N@10).}
    \label{fig:crar_threshold_ndcg10}
\end{figure}

\noindent\textbf{Retrieval Threshold $\delta$.}
As shown in Figure~\ref{fig:crar_threshold_ndcg10}, low retrieval thresholds have little impact on recommendation performance, possibly because local and global retrieval already prioritize highly relevant memories. However, an excessively high threshold also filters out some valuable memories, reducing the available collaborative knowledge and thereby weakening the effectiveness of \crar.

\begin{figure}[htp]
    \centering
    \includegraphics[width=\linewidth]{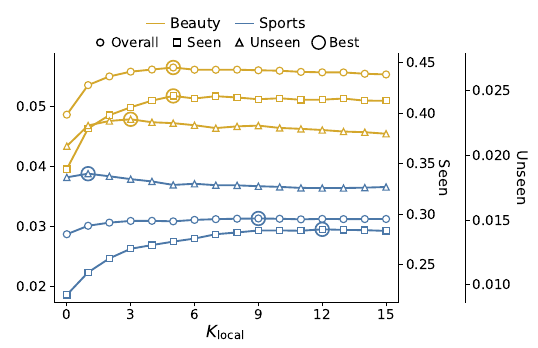}
    \caption{Effect of the number of local memories $K_{\mathrm{local}}$ on recommendation performance (N@10).}
    \label{fig:crar_local_samples_ndcg10}
\end{figure}

\noindent\textbf{Number of Local Memories $K_{\mathrm{local}}$.}
From Figure~\ref{fig:crar_local_samples_ndcg10}, we observe that as $K_{\mathrm{local}}$ increases, both Overall and Seen performance initially improve and then stabilize, indicating that local retrieval enhances TP memorization, while adaptive weighting may help suppress interference from additional memories. Interestingly, a small number of local memories can also improve prediction performance on unseen transitions, possibly due to the generalization ability of user interest representations from semantic contrastive learning.

\begin{figure}[htp]
    \centering
    \includegraphics[width=\linewidth]{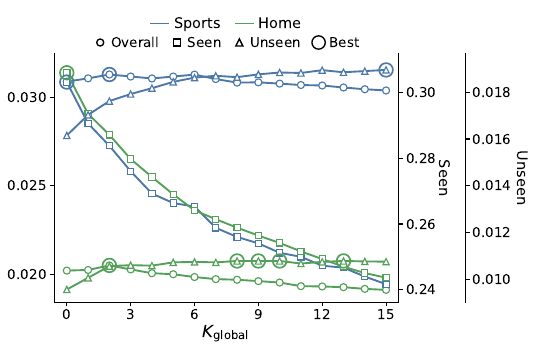}
    \caption{Effect of the number of global memories $K_{\mathrm{global}}$ on recommendation performance (N@10).}
    \label{fig:crar_global_samples_ndcg10}
\end{figure}

\noindent\textbf{Number of Global Memories $K_{\mathrm{global}}$.} From Figure~\ref{fig:crar_global_samples_ndcg10}, we observe that as $K_{\mathrm{global}}$ increases, performance on unseen transitions generally improves, whereas that on seen transitions declines considerably. This suggests that global retrieval enhances generalization by leveraging broader collaborative knowledge. However, the absence of a shared source item constraint may also interfere with TP memorization. Therefore, $K_{\mathrm{global}}$ can be flexibly adjusted to balance memorization and generalization according to application needs.

\section{Performance on MovieLens-1M}

To assess the effectiveness of \mymodel across recommendation scenarios, we further evaluate it on MovieLens-1M \cite{MovieLens}, a movie recommendation dataset with over one million ratings, using the same evaluation protocol as the main experiments. In our experimental setting, MovieLens-1M has an interaction density of 1.68\% and an average sequence length of 39.56, both substantially higher than those of the four Amazon datasets. As shown in Table~\ref{tab:movielens_performance}, \mymodel outperforms all baselines across all metrics, with a 14.2\% relative gain in N@10 over the best baseline. Notably, all models perform substantially better on MovieLens-1M than on the Amazon datasets, possibly because richer interaction data facilitates better modeling of user preferences and collaborative relationships. Despite a smaller relative N@10 gain, \mymodel achieves a larger absolute gain than on any of the four Amazon datasets, further demonstrating its effectiveness across recommendation scenarios.

\begin{table}[htbp]
    \centering
    \caption{Performance comparison on MovieLens-1M. Best results are bolded and best baseline results are underlined.}
    \label{tab:movielens_performance}
    \normalsize
    \setlength{\tabcolsep}{3pt}
    \renewcommand{\arraystretch}{1.0}
    \begin{tabular*}{\columnwidth}{@{\extracolsep{\fill}}lrrrr@{}}
        \toprule
        \textbf{Model} & N@5 & N@10 & H@5 & H@10 \\
        \midrule
        SASRec+      & 0.0614 & 0.0812 & 0.0964 & 0.1584 \\
        DuoRec       & 0.0512 & 0.0699 & 0.0856 & 0.1438 \\
        AdaRetrieval & 0.0476 & 0.0683 & 0.0941 & 0.1585 \\
        HSTU         & 0.0359 & 0.0513 & 0.0624 & 0.1107 \\
        RaSeRec      & 0.0444 & 0.0603 & 0.0710 & 0.1208 \\
        \midrule
        TIGER        & 0.0599 & 0.0751 & 0.0919 & 0.1396 \\
        RPG          & \underline{0.0654} & \underline{0.0853} & \underline{0.0997} & \underline{0.1617} \\
        TrieRec      & 0.0645 & 0.0829 & 0.0981 & 0.1550 \\
        OMG          & 0.0638 & 0.0806 & 0.0978 & 0.1502 \\
        \midrule
        \textbf{\mymodel}
        & \textbf{0.0745} & \textbf{0.0974}
        & \textbf{0.1160} & \textbf{0.1876} \\
        \midrule
        \textbf{vs. Best}
        & \increasedelta{13.9\%} & \increasedelta{14.2\%}
        & \increasedelta{16.3\%} & \increasedelta{16.0\%} \\
        \bottomrule
    \end{tabular*}
\end{table}

\section{Efficiency and Resource Consumption Analysis}
As shown in Table~\ref{tab:efficiency_analysis}, \mymodelbase exhibits clear efficiency advantages over AGR baselines. Compared with TIGER, it reduces training time per epoch by 56.88\%, inference time by 40.64\%, and peak GPU memory usage by 56.68\%. These efficiency gains may be attributed to the use of a single soft token per item, which shortens the encoder input sequence, and the information bottleneck created by the CCB, which compresses the decoding context, thereby reducing the computational costs of encoding and cross-attention. Moreover, \crar refines predictions through lightweight similarity computations over a small set of candidate items without additional autoregressive decoding, increasing inference time by only 1.22\% on Toys.

\begin{table*}[htp]
    \centering
    \caption{Efficiency and resource consumption on the Toys dataset, measured on an NVIDIA RTX 3090 GPU with a power limit of 245 W. Train, Infer, GPU, and Params denote the training time per epoch, total test inference time, peak GPU memory usage, and number of model parameters, respectively. FLOPs/User and Latency/User denote the average FLOPs and inference latency per user, respectively.}
    \label{tab:efficiency_analysis}

    \begingroup
    \renewcommand{\arraystretch}{0.95}
    \setlength{\tabcolsep}{2.5mm}
    \resizebox{\linewidth}{!}{%
    \begin{tabular}{@{}l*{6}{r}@{}}
        \toprule
        \textbf{Model}
        & \textbf{Train (s)}
        & \textbf{Infer (s)}
        & \textbf{GPU (MiB)}
        & \textbf{Params (M)}
        & \textbf{FLOPs/User (G)}
        & \textbf{Latency/User (ms)} \\
        \midrule
        \multicolumn{7}{c}{\textit{IID-based Models}} \\
        \midrule
        SASRec+                 & 1.9502 & 0.0965 & 476 & 1.7275 & 0.011122 & 0.004972 \\
        BERT4Rec                & 5.3186 & 0.1879 & 484 & 1.9546 & 0.019224 & 0.009680 \\
        DuoRec                  & 10.0677 & 0.1674 & 724 & 1.9258 & 0.019191 & 0.008623 \\
        MASR                    & 11.1524 & 0.1340 & 1024 & 6.5646 & 0.019191 & 0.006901 \\
        MMSR                    & 204.3069 & 15.0950 & 14994 & 1.8307 & 0.128927 & 0.777612 \\
        AdaRetrieval            & 2.4739 & 0.1172 & 508 & 2.1534 & 0.019191 & 0.006039 \\
        HSTU                    & 5.7054 & 0.1361 & 880 & 1.6932 & 0.010016 & 0.007009 \\
        RaSeRec                 & 10.0708 & 0.1360 & 702 & 1.9258 & 0.019191 & 0.007006 \\
        ReaRec                  & 3.8749 & 0.1736 & 632 & 1.9261 & 0.020808 & 0.008945 \\
        ManCAR                  & 10.8404 & 0.8511 & 1066 & 1.9259 & 0.050941 & 0.043845 \\
        ReAd                    & 2.4469 & 0.1492 & 530 & 1.9258 & 0.019191 & 0.007688 \\
        REDS                    & 6.1567 & 0.2567 & 1126 & 4.0813 & 0.071778 & 0.013225 \\
        \midrule
        \multicolumn{7}{c}{\textit{SID-based Models}} \\
        \midrule
        VQ-Rec                  & 3.4789 & 0.2503 & 710 & 1.4481 & 0.019191 & 0.012895 \\
        TIGER                   & 18.3298 & 4.9193 & 2470 & 3.6401 & 0.668083 & 0.253415 \\
        LETTER                  & 18.3298 & 4.9193 & 2470 & 3.6401 & 0.668083 & 0.253415 \\
        RPG                     & 13.0836 & 0.9153 & 1740 & 3.5674 & 0.102941 & 0.047149 \\
        DiffGRM                 & 7.4740 & 3.2927 & 1354 & 1.6020 & 0.683385 & 0.169624 \\
        LLaDARec                & 63.2316 & 89.2872 & 9240 & 4.7493 & 31.108547 & 4.599587 \\
        CARD                    & 18.3298 & 4.9193 & 2470 & 3.6401 & 0.668083 & 0.253415 \\
        TrieRec                 & 19.9142 & 4.9829 & 2760 & 4.0844 & 0.685778 & 0.256694 \\
        OMG                     & 15.6882 & 4.7139 & 2078 & 7.1995 & 0.572109 & 0.242834 \\
        \midrule
        \textbf{\mymodelbase} & 7.9030 & 2.9200 & 1070 & 4.1343 & 0.574363 & 0.150422 \\
        \textbf{\mymodel}     & 7.9030 & {\color{red}\scriptsize $\uparrow$1.22\%} 2.9555 & {\color{red}\scriptsize $\uparrow$0.56\%} 1076 & 4.1343 & {\color{red}\scriptsize $\uparrow$0.04\%} 0.574582 & {\color{red}\scriptsize $\uparrow$1.22\%} 0.152251 \\
        \bottomrule
    \end{tabular}%
    }
    \endgroup
\end{table*}

\section{Time Complexity Analysis}
Let $d$ denote the hidden dimension. Assuming fixed network depth and codebook size, no KV caching, and Flat global retrieval, we analyze the time complexity of the main operations in per-user inference and offline memory bank construction.

\noindent\textbf{\mymodelbase.} The time complexity of history encoding is $O(L^2d+Ld^2)$. When $\ell_u=1$, each decoding step requires $O(m^2d+md^2)$ per beam. With a beam width of $|\mathcal{B}_u|$ and $m$ autoregressive decoding steps, the total time complexity of history encoding and candidate generation is
\begin{equation}
T_{\mathrm{gen}}=O\left(
L^2d+Ld^2+|\mathcal{B}_u|m^2d(m+d)
\right).
\end{equation}
Semantic reranking requires $O(|\mathcal{B}_u|d+|\mathcal{B}_u|\log|\mathcal{B}_u|)$. Therefore, the per-user inference time complexity of \mymodelbase is
\begin{equation}
O\left(T_{\mathrm{gen}}+|\mathcal{B}_u|\log|\mathcal{B}_u|\right).
\end{equation}
\noindent\textbf{Memory Bank Construction.} Precomputing semantic representations for all items requires $O(|\mathcal{I}|d^2)$. For $N$ training samples, semantic interest extraction and candidate generation require $O(NT_{\mathrm{gen}})$, while computing retrieval keys and memory reliability scores and constructing indices jointly require $O(Nd)$. Therefore, the total time complexity of offline memory bank construction is
\begin{equation}
O\left(|\mathcal{I}|d^2+N(T_{\mathrm{gen}}+d)\right).
\end{equation}
\noindent\textbf{Memory Retrieval and Augmentation.} The worst-case time complexity of local and global retrieval is $O(Nd)$. Computing preference distributions and performing adaptive fusion over the expanded candidate set $\mathcal{C}_u$ require $O((|R_u|+1)|\mathcal{C}_u|d)$, where $|R_u|\leq K_{\mathrm{local}}+K_{\mathrm{global}}$. Therefore, with fixed beam width and retrieval limits, the additional inference time complexity introduced by \crar is
\begin{equation}
O\left(Nd+(|R_u|+1)|\mathcal{C}_u|d\right).
\end{equation}

\section{Discussion on Data Leakage}
The collaborative memory bank is constructed exclusively from training samples, with all stored target items originating from training labels. During inference, \crar retrieves collaborative memories based solely on the observed interaction history and leverages collaborative knowledge from training data to refine predictions. The target items of test samples are used only for performance evaluation and are never artificially injected into the retrieval or prediction process. Therefore, both memory bank construction and inference rely solely on training data and observed interaction histories, without introducing data leakage.

\end{document}